\documentclass{article}

\usepackage{arxiv}

\usepackage[utf8]{inputenc} 
\usepackage[T1]{fontenc}    
\usepackage{microtype}      
\usepackage{natbib}
\usepackage{doi}
\usepackage{authblk}
\usepackage{etoc}
\usepackage{titlesec}

\usepackage{amsmath,amssymb,amsfonts}
\usepackage{amsthm}
\usepackage{mathrsfs}
\usepackage{nicefrac}

\usepackage{graphicx}
\usepackage{xcolor}

\usepackage{booktabs}
\usepackage{multirow}

\usepackage[skip=2pt,font=footnotesize]{caption}
\usepackage{subcaption}

\usepackage{algorithm}
\usepackage{algorithmicx}
\usepackage{algpseudocode}
\usepackage{listings}

\usepackage{url}            
\usepackage{hyperref}
\usepackage{orcidlink}
\usepackage{cleveref}

\newcommand{\rci}[2]{{\tiny[#1, #2]}}

\title{Mapping geometric attention in protein design with Orbital Attention}

\newbox{\orcid}\sbox{\orcid}{\includegraphics[scale=0.06]{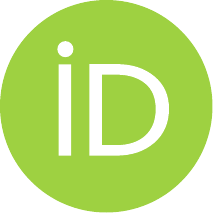}} 
\author[1,2]{%
	\href{https://orcid.org/0009-0000-6404-561X}{\usebox{\orcid}\hspace{1mm}Axel Giottonini\thanks{\texttt{axel.giottonini@unibe.ch}}}%
}
\author[1,3,*]{%
	\href{https://orcid.org/0000-0001-5705-4964}{\usebox{\orcid}\hspace{1mm}Thomas Lemmin\thanks{\texttt{thomas.lemmin@unibe.ch}}}%
}
\affil[1]{Institute of Biochemistry and Molecular Medicine, University of Bern, Bern, Switzerland}
\affil[2]{Graduate School for Cellular and Biomedical Sciences, University of Bern, Bern, Switzerland}
\affil[3]{Department of Digital Medicine, University of Bern, Bern, Switzerland}

\affil[*]{Correspondence: thomas.lemmin@unibe.ch}

\renewcommand{\shorttitle}{Orbital Attention}

\newcommand{\listson}{\addtocontents{lof}{\protect\setcounter{tocdepth}{2}}%
                      \addtocontents{lot}{\protect\setcounter{tocdepth}{2}}%
                      \addtocontents{loa}{\protect\setcounter{tocdepth}{2}}}

\newcommand{\listsoff}{\addtocontents{lof}{\protect\setcounter{tocdepth}{-10}}%
                       \addtocontents{lot}{\protect\setcounter{tocdepth}{-10}}%
                       \addtocontents{loa}{\protect\setcounter{tocdepth}{-10}}}

\hypersetup{
pdftitle={Mapping geometric attention in protein design with Orbital Attention},
pdfauthor={Axel Giottonini, Thomas Lemmin},
pdfkeywords={protein design, inverse folding, geometric attention, spherical harmonics, protein structure, interpretability},
}

\begin{document}

\listsoff

\maketitle

\begin{abstract}
Protein design models are commonly evaluated by sequence recovery and structural agreement, which do not reveal which features of the input structure inform their predictions. Here, we introduce Orbital Attention (OA), an attention mechanism whose scores are explicit functions of inter-residue distance and direction in a residue-local frame, allowing attention to be analyzed as a spatial map of backbone geometry. Integrated into ProteinMPNN, OA improves sequence recovery but not refolding performance. Its attention develops reproducible directional preferences at distances associated with side-chain contacts, and perturbing attention weights reduces sequence recovery. The resulting patterns are associated with specific residue-type combinations, although residue identity does not enter the pairwise score. Analysis of annotated disulfide bonds further shows that much of the correspondence between attention scores and structural annotations is explained by backbone geometry already present in the input. Together, these results establish an approach combining reproducibility tests, perturbations, geometric characterization and independent annotations to investigate which structural patterns models represent, how their predictions depend on them, and what can be inferred from their correspondence with known structural features.
\end{abstract}

\keywords{protein design \and inverse folding \and geometric attention \and spherical harmonics \and protein structure \and interpretability}

\section{Introduction}
Deep learning has made inverse folding, the prediction of amino acid sequences compatible with a given protein backbone, a central component of computational protein design \citep{dauparas2022proteinmpnn, hsu2022esmif, gao2023pifold, krapp2024carbonara}. These models are commonly evaluated \textit{in silico} by native sequence recovery and by the agreement between the target backbone and the structure predicted for the designed sequence \citep{jumper2021alphafold, lin2022esmfold, wohlwend2024boltz1, passaro2025boltz2}. However, these metrics can rank models inconsistently \citep{yang2023ifdd, birnbaum2026potts}, and their relationship with experimental success remains incompletely characterized. More fundamentally, these metrics do not reveal which geometric features a model uses or when its predictions become unreliable. Addressing this gap requires methods that make the internal computations of protein design models accessible to analysis, with the aim of developing more reliable models.

Attention mechanisms offer a potential route to this goal. Their weights explicitly represent how information is weighted between pairs of inputs, providing a starting point for investigating how deep learning models process input information. In protein language models, attention patterns have been associated with residue contacts, binding sites, and other functionally relevant features \citep{vig2020bertology, nayar2025paying, rodella2024temberture}. In structure-based models, the corresponding question is which spatial relationships between residues receive high attention and how these patterns relate to known structural features.

However, attention weights do not necessarily reflect the contribution of the corresponding inputs to model predictions \citep{jain2019attention, wiegreffe2019attention, serrano2019attention}. Nor does a reproducible pattern necessarily reveal a learned relationship, as some attribution maps remain largely unchanged when model parameters or training labels are randomized \citep{adebayo2018sanity}. Interpreting attention therefore requires empirical validation against four criteria: evidence that attention influences model predictions, a description of its patterns in terms of inter-residue distances and directions, their reproduction by independently trained models but not by untrained ones, and their agreement with structural or functional annotations not used during training.
  
Existing architectures incorporate geometry into protein representations and attention, but do not explicitly parameterize attention scores as functions of inter-residue distance and direction. ProteinMPNN encodes backbone geometry in its edge features and aggregates messages from neighbouring residues without explicit attention weights \citep{dauparas2022proteinmpnn}. Invariant Point Attention (IPA) computes scores from distances between learned points in residue-local frames. The Platonic Transformer (PT) uses rotary position embeddings defined relative to finite rotation groups \citep{jumper2021alphafold, islam2025platonic}. In both cases, the score's directional dependence is implicit in the geometric construction. Spherical harmonics provide a complete orthonormal basis for square-integrable functions on the sphere. They are widely used to construct geometric features and equivariant kernels in molecular neural networks \citep{thomas2018tensor, anderson2019cormorant, gasteiger2020dimenet, gasteiger2021gemnet, liu2022spherenet, batzner2022nequip}, including the SE(3)-Transformer and Equiformer \citep{fuchs2020se3, liao2022equiformer}. To our knowledge, they have not been used to parameterize attention scores explicitly as functions of direction in a residue-local frame.

Here, we introduce Orbital Attention (OA), which uses spherical harmonics to parameterize attention between residues as a function of their distance and relative direction in the local frame of the attending residue. This creates a field around each residue that is invariant to rotations and translations of the protein and can be directly analyzed. We instantiate OA into the encoder of ProteinMPNN and find that, despite having no access to amino acid identities, the encoder develops a reproducible directional preference at distances associated with side-chain contacts. This pattern persists across independent training runs and is not reproduced by an untrained attention module. Analysis of annotated disulfide bonds shows that the attention tracks the backbone geometry of cysteine pairs, largely inherited from the input features, and not the formation of the bond. These findings demonstrate how an explicit, geometrically grounded attention mechanism can reveal both the structural patterns learned by a model and the limits of what those patterns tell us.

\begin{figure}[t]
  \centering
  \includegraphics[width=.95\linewidth]{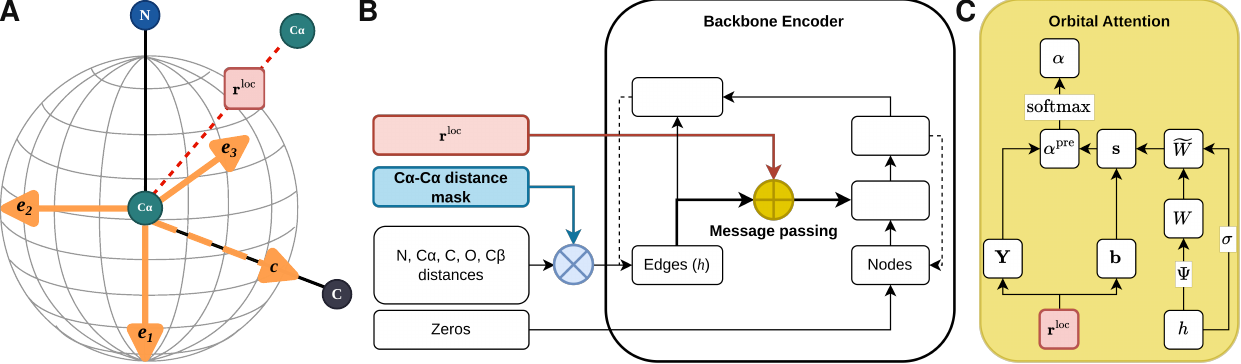}
    \caption{
        \textbf{Orbital Attention (OA) architecture within the ProteinMPNN encoder.} 
        (\textbf{A}) Construction of local backbone frames $\mathcal{F}_i$. The displacement to neighbor $j$ is projected onto $\mathcal{F}_i$ to yield the invariant local vector $\hat{\mathbf{r}}_{ij}^{\,\mathrm{loc}}$. 
        (\textbf{B}) Augmented encoder workflow. Edge and node features undergo alternating updates, with the invariant geometry $\mathbf{r}^\mathrm{loc}_{ij}$ injected into the message passing via the OA kernel. 
        (\textbf{C}) OA scoring cell. Edge features pass through weight ($\mathrm{MLP}_\Psi$) and gate ($\mathrm{MLP}_\sigma$) networks to form the filter matrix $\widetilde{W}$. Its contraction with radial basis $\mathbf{b}_{ij}$ and spherical harmonics $\mathbf{Y}_{ij}$ produces geometry-aware logits, which are softmax-normalized to attention weights $\alpha_{ij}$.
    }
  \label{fig:1}
\end{figure}

\section{Results}
Standard inverse folding metrics evaluate model outputs but do not reveal how an encoder uses backbone geometry. We hypothesized that defining attention explicitly in terms of inter-residue distance and direction would make this geometric dependence measurable, and that the resulting attention patterns could be evaluated against the four criteria introduced above. To test this, we integrated Orbital Attention (OA) into the encoder of ProteinMPNN (Figure~1). In OA, the attention score of the edge from residue $i$ to residue $j$ depends on the inter-residue distance and on the direction of $j$ in the local backbone frame of $i$, both invariant to global rotations and translations (Algorithm~\ref{alg:orbital_attention}). The score can therefore be mapped directly over distance and direction. Its degree-0, 1 and 2 components have the shapes of s, p and d orbitals, which gives the module its name. We first evaluated sequence recovery and refolding, then investigated what the attention patterns reveal about the use of backbone geometry by the model.

\subsection*{Sequence recovery and refolding rank the models differently}
\label{sec:results-metrics}

\begin{table}[t]
\centering
\captionsetup{width=\textwidth}
\caption[Model metrics]{
\textbf{Model metrics.}
Sequence-based and structure-based metrics on the monomeric evaluation set.
\emph{Vanilla} is the released ProteinMPNN model; GAT3 and OA3 were initialized from its checkpoint and trained with three seeds each.
\emph{Native}: native sequence refolded by Boltz-2.
\emph{Score}: negative log-likelihood of the native sequence (lower is better).
\emph{Rec.}: native sequence recovery.
\emph{TM-score} and \emph{RMSD}: agreement between the native structure and the Boltz-2 prediction for the designed sequence.
\emph{TM-score $> 0.5$}: percentage of designs above this threshold, over all backbones and for backbones whose refolded native sequence is at most (\emph{Nat. $\leq 0.5$}) or above (\emph{Nat. $> 0.5$}) 0.5.
Mean $\pm$ s.d. over backbones, averaged over seeds; per-seed values in Supplementary Table~\ref{tab:model-metrics-details}.
    n/a: not applicable.
}
\label{tab:model-metrics}
\begin{tabular}{cccccccc}
\toprule
 & Score & Rec. (\%) & TM-score & \multicolumn{3}{c}{TM-score $> 0.5$ (\%)} & RMSD (\AA)\\
\cmidrule(lr){5-7}
 & & & & All & Nat. $\leq 0.5$ & Nat. $> 0.5$ &\\
\midrule
Native  & n/a             & n/a        & $0.70 \pm 0.28$ & 69 & 0  & 100 & $8.7 \pm 8.4$ \\
Vanilla & $0.88 \pm 0.10$ & $48 \pm 7$ & $0.69 \pm 0.24$ & 73 & 55 & 82  & $9.2 \pm 8.0$ \\
GAT3    & $0.86 \pm 0.11$ & $47 \pm 6$ & $0.70 \pm 0.24$ & 75 & 59 & 83  & $8.9 \pm 7.7$ \\
OA3     & $0.74 \pm 0.11$ & $53 \pm 7$ & $0.64 \pm 0.25$ & 65 & 46 & 75  & $10.2 \pm 7.9$ \\
\bottomrule
\end{tabular}
\end{table}

We first asked how OA compares with ProteinMPNN under the two standard \textit{in silico} metrics. We compared ProteinMPNN \citep{dauparas2022proteinmpnn} (\emph{Vanilla}), a control with generic graph attention \citep{velivckovic2017graph} (GAT3), and the three-layer OA model (OA3) (Table~1). Each model was trained from scratch on the same training set and fine-tuned from the same ProteinMPNN checkpoint at a coordinate-noise level of $\sigma = 0.20$ (Supplementary Tables~\ref{tab:model-metrics-details}--\ref{tab:fraction-per-seed}). In both regimes, OA3 achieved higher native sequence recovery than the other two models. From scratch, OA3 reached 48--51\% recovery, compared with 43--45\% for Vanilla and 44--45\% for GAT3. After fine-tuning, OA3 reached 52--53\%, compared with 48\% for Vanilla and 47\% for GAT3. In both regimes, the margin exceeded the spread between the seeds of OA3.

OA3 also showed greater data efficiency. Trained from scratch on the 40\% smallest sequence clusters, OA3 reached 44--45\% recovery comparable to the score of Vanilla on all clusters (43--45\%). GAT3 required 80\% of the clusters to reach this level, and OA3 trained on 20\% reached only 40\%. Since OA3 and GAT3 are attention variants of the same backbone, differing in the angular dependence of the score, this contrast isolates the scoring function.

The order reversed for refolding, where OA3 ranked last. We evaluated the designs with Boltz-2 \citep{wohlwend2024boltz1, passaro2025boltz2} in single-sequence mode. OA3 had a mean TM-score of 0.64--0.65, and 65--66\% of its designs exceeded a TM-score of 0.5 \citep{zhang2004tmscore}, compared with 73\% for Vanilla and 74--77\% for GAT3.

Refolding depended more on the backbone than on the model. When the evaluation set was split by whether the native sequence itself refolds above this threshold, the fraction of successful designs differed between the two subsets by 19--32 percentage points in each of the seven runs (one Vanilla, three GAT3 and three OA3), exceeding any difference between architectures. Designs from Vanilla and GAT3 also exceeded the threshold more often than the native sequences did (73\% and 74--77\% compared with 69\%). Thus, recovery and refolding rank the models differently, and under this predictor refolding separates backbones more than models. Neither metric describes what the encoder extracts from the backbone, which motivates analyzing the attention directly.

\subsection*{Attention influences the predictions of OA models}
\label{sec:results-score}

As a first criterion for interpreting attention, we asked whether the predictions of the model depend on its attention weights. A structured pattern is not necessarily functionally relevant, since a model may produce similar predictions when the weights are changed \citep{jain2019attention}. We therefore perturbed attention during sequence generation and measured the resulting change in native sequence recovery (Supplementary Table~\ref{tab:ablations}). We used two perturbations to distinguish the effect of the distribution of attention weights from the effect of which residues receive them. In the uniform perturbation, each residue's attention budget assigned to other residues was distributed equally among them. In the permuted perturbation, the original weights were randomly reassigned among the other residues, preserving their distribution but changing their assignment. Both perturbations preserved the self-attention weight.

The effect of these perturbations differed markedly between OA3 and GAT3. Perturbing all three layers of OA3 reduced native sequence recovery by 18 percentage points with the uniform perturbation and by 22 with the permuted perturbation. Contrary to GAT3 where both perturbations reduced the recovery by only one point. The predictions of OA3 are therefore sensitive to its attention, whereas those of GAT3 are nearly insensitive to its generic graph attention.

We next examined which layers of OA3 account for this sensitivity. While the non-self budget is highest in layer 1 (97--98\%), compared with 11--12\% in layer 2 and 15--17\% in layer 3 (Supplementary Table~\ref{tab:non-self-budget-details}), perturbing layer 2 caused the largest losses. Sequence recovery dropped by 9 percentage points with uniform weights and 12 with permuted weights, compared with 2 and 9 in layer 1 and 3 in layer 3. In layer 1, permuting cost more than making the weights uniform (9 compared with 2 points), which suggests that misassigned weights are more damaging than no preference. Conversely, GAT3 keeps 98\% and 87--98\% of its attention weight on other residues in layers 1 and 2, yet its predictions are nearly insensitive to its attention. The non-self budget therefore does not measure the influence of a layer.

Mapping the attention of OA over the distance and direction of the attended residue (Figure~2) requires a layer that satisfies three conditions: (i) its score is determined by the geometry of the pair, (ii) its map is not compressed, and (iii) the predictions depend on it. No layer of OA3 satisfies all three. The score of layer 1 depends only on the backbone geometry and the sequence separation of the pair, and its map is not compressed, but the predictions are less sensitive to it. The predictions are most sensitive to layer 2, but its score is computed from representations that have already aggregated the neighborhood, and its small non-self budget compresses its map toward zero.

We decided therefore to train a single-layer implementation of OA, which we refer to as OA1 (Supplementary Table~\ref{tab:model-metrics-details}). This model is smaller than OA3 and has lower sequence recovery, as expected from its reduced depth. In backbone-matched comparisons, OA1 recovered six percentage points fewer native residues and assigned the native sequence a negative log-likelihood 0.17 higher than OA3 (both $P < 0.001$; Supplementary Table~\ref{tab:model-metrics-oatest}). The difference in refolding was smaller and comparable to the variation between OA3 seeds. The TM-score differed by 0.01 ($P = 0.03$)) and C$\alpha$ RMSD by 0.1\,\AA{} ($P = 0.45$).

To test whether the predictions of OA1 depend on its attention, we applied the uniform and permuted perturbations, which reduced native sequence recovery from 46\% to 29\% and 25\%, respectively (Supplementary Table~\ref{tab:ablations}). The attention score is computed from the initial edge embedding, which encodes the backbone geometry and sequence separation of each residue pair. The attention weight, however, is not exclusively pairwise: softmax normalization makes it depend on the other neighbors of the attending residue. The attention patterns can therefore also reflect local neighborhood properties, including residue burial.

Since the predictions of OA1 depend on an attention score defined by the geometry and sequence separation of the pair, OA1 allows us to ask what this attention encodes. In the following sections, we examine it in depth and test the effect of the neighborhood.

\subsection*{Training determines where the score concentrates}
\label{subsec:results-geometry}

\begin{figure}[t]
    \includegraphics[width=\textwidth]{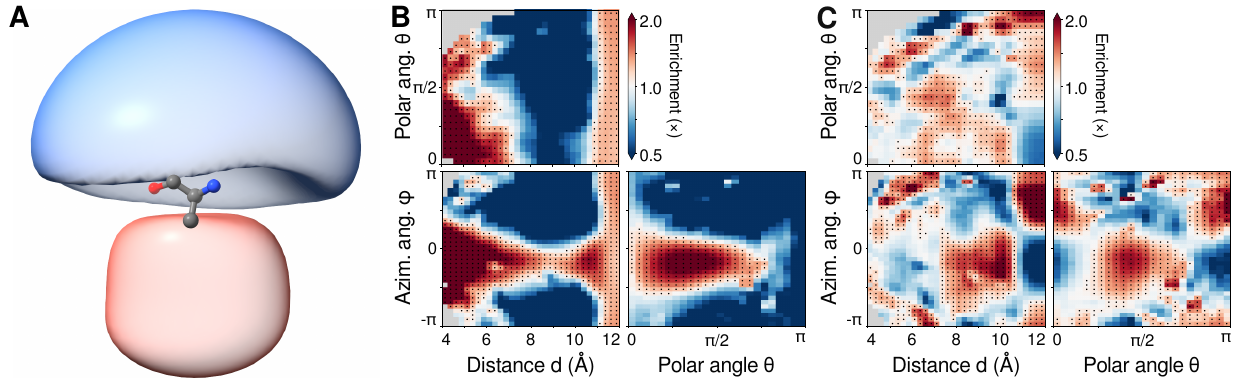}
    \caption[Geometric score maps of OA1]{
        \textbf{Geometric score maps of OA1.}
        Enrichment of the layer-1 budget-weighted score as a function of the position of the attended residue in the local frame of the attending residue.
        \textbf{A.} Three-dimensional surfaces of the enriched (red) and suppressed (blue) regions around the attending residue, whose backbone atoms are shown.
        \textbf{B.} Score map binned over distance $d$, polar angle $\theta$ and azimuth $\phi$, shown as the three two-dimensional projections $d \times \theta$, $d \times \phi$ and $\theta \times \phi$.
        \textbf{C.} Double-centered score map, the same maps with row and column effects removed.
        Colors give the enrichment relative to the baseline of 1 (log scale); dots mark cells with a 95\,\% bootstrap interval entirely above or below 1; gray cells are not reliably estimated.
    }
    \label{fig:2}
\end{figure}

To test whether the directional pattern results from training, we compared independently trained OA1 models with an untrained OA module. Training determines where the score is anisotropic, not whether it is. Independently trained seeds agree at $r = 0.98$--$0.99$ on the raw maps and $0.94$--$0.98$ after double-centering, compared with $-0.24$ to $0.12$ and $0.03$--$0.18$ for the untrained module (Supplementary Table~\ref{tab:persistence-score}). The untrained module is also anisotropic, with cells whose intervals exclude the additive background, but its directional pattern differs from the trained one.

In all three trained seeds, the score concentrates in one direction and one distance band. The direction is that of the attending residue's own C$\beta$, on the side of its side chain. After double-centering the $(d,\varphi)$ panel, the C$\beta$ enrichment remains between 7.5 and 10\,\AA{}. A second enriched shell lies between 11.0 and 12.0\,\AA{}, at the upper end of the analyzed range (Figure~2).

The number of neighbors of the attending residue does not explain this pattern. Maps computed within tertiles of the non-self neighbor count $K$ agree at a level comparable to that between seeds (Supplementary Table~\ref{tab:nbr-tertile-geom}). The edge features encode the distances between the backbone and virtual C$\beta$ atoms of both residues. Within C$\alpha$--C$\alpha$ distance bins below 10\,\AA{}, the score correlated negatively with the distance from the attending C$\beta$ to the attended C$\alpha$ and C$\beta$ (Spearman $\rho = -0.83$ to $-0.65$ across seeds). The mirrored distances, from backbone atoms of the attending residue to the attended C$\beta$, correlated more weakly ($|\rho| \leq 0.39$). This asymmetry is consistent with a score that tracks the position of the attended residue relative to the attending C$\beta$, although the correlations do not establish it.

Removing the angular dependence of the score at generation time reduced the recovery of OA1 from 46\% to 29\% and that of OA3 from 52\% to 30\% (Supplementary Table~\ref{tab:ablations}). In OA3, the loss is largest in layer 2 (11 points, compared with 1 in layer 1 and 4 in layer 3), the layer most sensitive to the attention perturbations. The predictions therefore depend on the angular component of the score.

\subsection*{The score is organized by sequence separation}

\begin{figure}[t]
    \includegraphics[width=\textwidth]{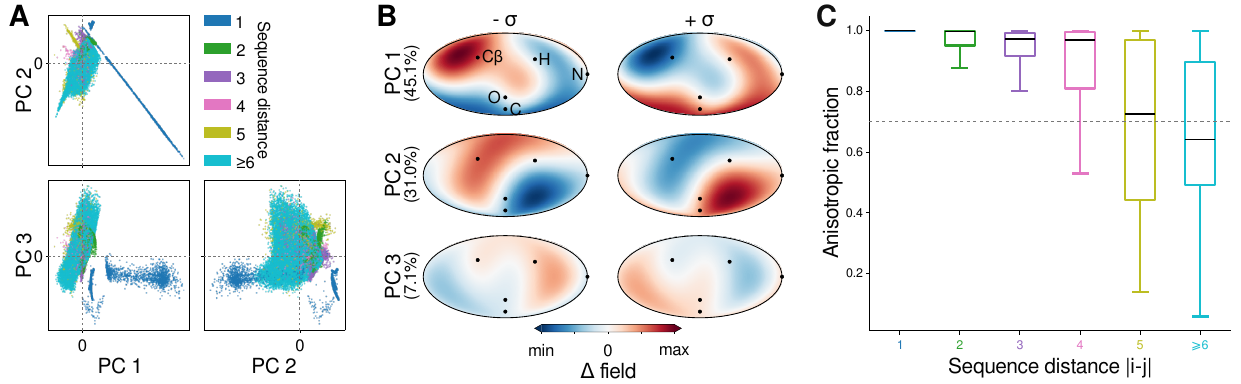}
    \caption[Spectral decomposition of the OA1 score]{
        \textbf{Spectral decomposition of the OA1 score.}
        Principal components (PCs) of the spherical-harmonic coefficients of the layer-1 score, one point per edge.
        \textbf{A.} Projections of the first three PCs, coloured by sequence distance $|i-j|$.
        Gray dashed lines mark zero on each axis.
        \textbf{B.} Modes of the angular field for PC 1 to PC 3 (rows), shown on a Mollweide projection as the change of the field at $-\sigma$ and $+\sigma$ along the PC.
        The percentage is the variance explained by each PC.
        Dots mark the directions of the backbone atoms C$\beta$, H, N, O and C.
        \textbf{C.} Anisotropic fraction by sequence distance, as box plots with the median as a black line.
        The dashed line marks an anisotropic fraction of 0.7.
    }
    \label{fig:3}
\end{figure}

To determine how the angular fields depend on sequence separation, we decomposed their spherical-harmonic coefficients into principal components (Figure~3). The leading components separate edges by sequence separation in all three seeds, and edges at separations of six or more form one group. This organization is already present in the untrained module, whose spectral kernel and degree gates are predicted from edge features that embed relative sequence position.

Training reshapes the anisotropy within these regimes. At separation three, the anisotropic fraction of an edge's field is 0.93--0.96 in the trained models and 0.66 in the untrained module. At separations of six or more, it is 0.65--0.72, within the untrained range of 0.63--0.75 (Supplementary Table~\ref{tab:seqdist-anisotropy}). The angular content nevertheless differs: the untrained module reaches $r = 0.03$--$0.18$ with the trained maps, compared with $0.94$--$0.98$ between seeds.

The models also use sequence separation during generation. Fixing the sequence offset of every edge to six reduced recovery by 7 points in Vanilla, 5 in GAT3, 13 in OA3 and 19 in OA1 (Supplementary Table~\ref{tab:ablations}). Since Vanilla has no attention, the offset acts on the edge features and not on the attention score alone. The larger losses in the OA models are consistent with attention that uses the edge embedding more directly, but this ablation does not establish it.

\subsection*{The score is elevated between interacting residue types}
\label{subsec:results-chemistry}

\begin{figure}[t]
    \includegraphics[width=\textwidth]{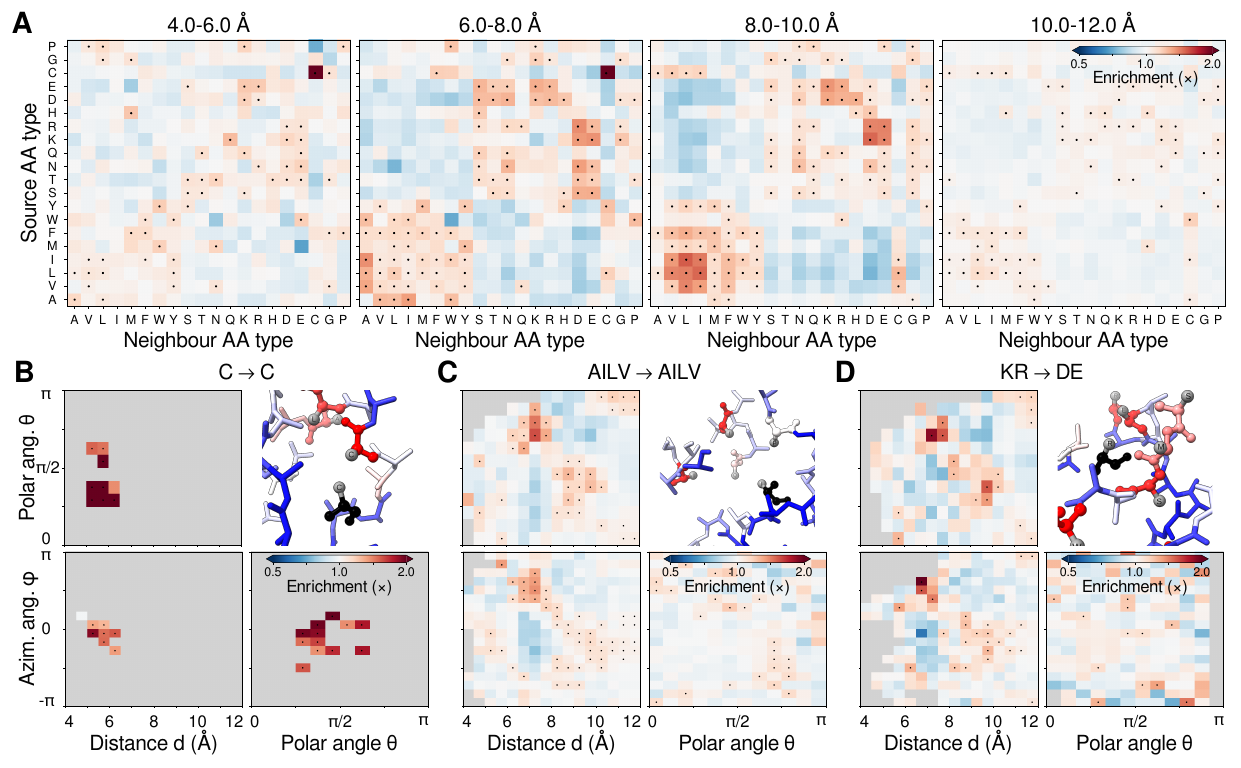}
    \caption[Residue-type dependence of the OA1 score]{
        \textbf{Residue-type dependence of the OA1 score.}
        Enrichment of the layer-1 budget-weighted score by residue type, for pairs with sequence distance $|i-j| \geq 6$.
        \textbf{A}, Double-centered residue-pair map, with the attending residue type as rows and the attended residue type as columns, in four distance bins.
        \textbf{B}--\textbf{D}, Enrichment maps over $d$, $\theta$ and $\phi$ for selected pairs: C$\to$C (\textbf{B}) and the double-centered maps AILV$\to$AILV (\textbf{C}) and KR$\to$DE (\textbf{D}).
        Top right of each panel: molecular environment of one attending residue (black), with the attended residues colored by their budget-weighted score.
        Residues with sequence distance below 6 are hidden for visibility.
        Colors give the enrichment relative to the baseline of 1 (log scale); dots mark cells with a 95\,\% bootstrap interval entirely above or below 1; gray cells are not reliably estimated.
    }
    \label{fig:4}
\end{figure}

The score of OA1 is enriched in the direction of the side chain of the attending residue, at distances characteristic of side-chain contacts. If this pattern reflects the geometry of side-chain contacts, the score should be elevated between residue types associated with such contacts, even though residue identities do not enter it. To test this, we grouped edges with a sequence separation of at least 6 by the residue types of the two residues and calculated the enrichment of the budget-weighted score relative to the additive expectation from the separate effects of each type (Figure~4).

Three groups dominate. First, aliphatic packing: alanine with isoleucine, leucine and valine at 6--8\,\AA{}, and these three with one another at 8--10\,\AA{}. Second, acidic--basic pairs: aspartate and glutamate with lysine and arginine, in both directions, at 6--10\,\AA{}. Third, acidic with polar residues: aspartate and glutamate with serine, threonine and asparagine at 6--8\,\AA{}. Four isolated pairs are also enriched: cysteine--cysteine at 4--8\,\AA{}, histidine to methionine at 4--6\,\AA{}, tyrosine to cysteine at 6--8\,\AA{} and tryptophan to cysteine at 10--12\,\AA{}.

The enriched pairs occur in all three seeds and in each of the four distance shells from 4 to 12\,\AA{}. They are reproduced between seeds ($r = 0.96$--$0.99$) but not by the untrained module ($r = -0.12$ to $0.24$; Supplementary Table~\ref{tab:persistence-aa}). These combinations are consistent with hydrophobic packing and with electrostatic and polar interactions, although the score alone does not establish that the pairs interact directly.

Since the normalization lets the neighborhood enter the budget-weighted score, we repeated the analysis in tertiles of the neighbor count $n$ of the attending residue. The cell-level maps changed ($r = 0.16$--$0.70$ between tertiles, below the between-seed agreement). The four groups, however, were enriched in each tertile, and the enrichment of the aliphatic and acidic--basic groups grew with $n$ (Supplementary Fig.~\ref{fig:s3}). Burial therefore affects the magnitude of the enrichment and not which residue types are enriched.

Cysteine pairs allow a test against an annotation that the model never used. To determine whether the score distinguishes disulfide-bonded pairs, we compared 3{,}566 annotated with 1{,}426 non-annotated cysteine pairs, matched on C$\alpha$--C$\alpha$ separation (4.2--7.0\,\AA{}). The score separated them in all three seeds (AUROC 0.91--0.92). The virtual C$\beta$--C$\beta$ distance, an input edge feature, did equally well (AUROC 0.93), and matching on it removed the difference (AUROC 0.50--0.55). The score therefore tracks the C$\beta$--C$\beta$ geometry of cysteine pairs and does not add to it.

When we also matched on $n$, a small difference remained (AUROC 0.57--0.60), equal to 8 to 11\,\% of the initial difference in mean score. Because the non-annotated class may contain unannotated bonds, this residual is a lower bound. Non-annotated cysteine pairs were also elevated over pairs without cysteine, which shows that part of the cysteine effect does not depend on an annotated bond (Supplementary Table~\ref{tab:ssbond-auroc}). The origin of the residual is unresolved. The mutual orientation of the peptide planes, which the edge features encode, and secondary-structure preferences would both produce it. We therefore report it as associated with the annotation and do not attribute it to the disulfide bond.

Thus, the score is elevated between residue types associated with side-chain contacts, and for cysteine this elevation is largely inherited from the input geometry.

\subsection*{The structure is reproducible across training conditions and across attention mechanisms}
\label{subsec:results-persistence}

\begin{table}[t]
\centering
\captionsetup{width=\textwidth}
\caption[Persistence of the geometric score maps]{
    \textbf{Persistence of the geometric score maps.}
    Agreement of the layer-1 score maps of each compared model with those of the reference, OA1 seed 0 (Pearson $r$ over the cells reliably estimated in both).
    \emph{Reference}: the two other seeds and an untrained OA module inserted in the Vanilla checkpoint.
    \emph{Cutoff radius}: OA1 models with the given radial-basis cutoff.
    \emph{Training fraction}: OA1 models trained from scratch on the given percentage of the training clusters; the 100\,\% model is distinct from the reference.
    \emph{Other architectures}: layer 1 of IPA and PT, trained from scratch.
    \emph{Score map}: budget-weighted score binned over distance $d$, polar angle $\theta$ and azimuth $\phi$, shown as the three two-dimensional projections.
    Brackets: 95\,\% bootstrap intervals over 2{,}000 protein-level resamples; they reflect sampling of evaluation proteins, not variability across training seeds.
}
\label{tab:persistence}
\begin{tabular}{lccc}
\toprule
Condition & $d \times \theta$ & $d \times \phi$ & $\theta \times \phi$ \\
\midrule
\multicolumn{4}{l}{\emph{Reference}} \\
Seed 1    & 0.98 \rci{0.98}{0.98} & 0.99 \rci{0.99}{0.99} & 0.99 \rci{0.99}{0.99} \\
Seed 2    & 0.99 \rci{0.99}{0.99} & 0.99 \rci{0.99}{0.99} & 0.99 \rci{0.99}{0.99} \\
Untrained & $-$0.24 \rci{$-$0.25}{$-$0.23} & 0.12 \rci{0.12}{0.13} & 0.01 \rci{0.01}{0.01} \\
\midrule
\multicolumn{4}{l}{\emph{Cutoff radius $r_{\max}$ (\AA)}} \\
8  & 0.77 \rci{0.77}{0.78} & 0.77 \rci{0.77}{0.78} & 0.84 \rci{0.84}{0.84} \\
10 & 0.73 \rci{0.73}{0.73} & 0.75 \rci{0.75}{0.76} & 0.91 \rci{0.91}{0.92} \\
14 & 0.67 \rci{0.67}{0.67} & 0.76 \rci{0.76}{0.76} & 0.90 \rci{0.90}{0.90} \\
16 & 0.63 \rci{0.63}{0.63} & 0.73 \rci{0.73}{0.74} & 0.88 \rci{0.88}{0.88} \\
\midrule
\multicolumn{4}{l}{\emph{Training fraction (\%)}} \\
10  & 0.62 \rci{0.62}{0.62} & 0.59 \rci{0.59}{0.60} & 0.75 \rci{0.75}{0.76} \\
20  & 0.86 \rci{0.86}{0.86} & 0.83 \rci{0.83}{0.83} & 0.89 \rci{0.89}{0.90} \\
40  & 0.93 \rci{0.93}{0.93} & 0.89 \rci{0.89}{0.89} & 0.92 \rci{0.92}{0.92} \\
80  & 0.94 \rci{0.94}{0.94} & 0.88 \rci{0.88}{0.89} & 0.92 \rci{0.92}{0.92} \\
100 & 0.93 \rci{0.93}{0.94} & 0.89 \rci{0.89}{0.89} & 0.95 \rci{0.95}{0.95} \\
\midrule
\multicolumn{4}{l}{\emph{Other architectures}} \\
IPA & 0.06 \rci{0.05}{0.07} & 0.07 \rci{0.06}{0.07} & $-$0.11 \rci{$-$0.12}{$-$0.11} \\
PT  & 0.68 \rci{0.67}{0.68} & 0.72 \rci{0.71}{0.72} & 0.88 \rci{0.88}{0.88} \\
\bottomrule
\end{tabular}
\end{table}

To determine whether the maps depend on the training conditions, we compared them with those of the reference OA1 across the cutoff radius of the radial basis, the noise of the initialization checkpoint and the fraction of training clusters (Table~2). Agreement is the Pearson correlation between two maps over the cells reliably estimated in both, computed for the raw maps and after double-centering. The agreement between seeds sets the reference level, and the untrained module sets the null.

The geometric maps are stable where the radial domain is preserved. The raw maps agree at 0.94--0.99 across checkpoint noise and at 0.88--0.95 at training fractions of 40\,\% or more. The cutoff radius changes the two kinds of map in opposite directions: from 8 to 16\,\AA{}, the raw agreement falls from 0.77 to 0.63, whereas the double-centered agreement rises from 0.47 to 0.89 (Supplementary Table~\ref{tab:persistence-score}). At 8 and 10\,\AA{}, the domain shared with the 4--12\,\AA{} reference is smaller. The double-centered geometric map is the least robust feature. Its $(d,\varphi)$ agreement falls to the untrained level at a cutoff of 10\,\AA{} (0.07) and with 10\,\% of the training clusters (0.08).

The residue-type maps are the most robust. After double-centering, their agreement is 0.87--0.99 in the three shells below 10\,\AA{}, across cutoff radius, checkpoint noise and training fraction, and it is lowest at 10\,\% and 20\,\% of the clusters. In the 10--12\,\AA{} shell it ranges from 0.49 to 0.96, again lowest at 10\,\%. The two smallest cutoff radii leave too few reliable cells to evaluate the outer shells.

To determine whether these maps are specific to spherical-harmonic attention, we compared them with those of layer 1 of Invariant Point Attention (IPA) and the Platonic Transformer (PT), the two geometric attention mechanisms of the Introduction. Both were trained under a shared from-scratch protocol and reached the epoch cap before early stopping, so their performance is not comparable with that of the other conditions. We therefore compare them with each other and only on map agreement. PT reproduces the residue-type enrichment of OA1 at 0.82--0.98, close to the between-seed level. IPA reaches only 0.06--0.35, which overlaps the untrained range ($-0.12$ to $0.24$). On the geometric maps, IPA is at the untrained level wherever the azimuth is involved (0.05 for $(d,\varphi)$ and 0.02 for $(\theta,\varphi)$, against 0.03 and 0.18 for the untrained module). It retains partial agreement on $(d,\theta)$ (0.48, against 0.05; Supplementary Tables~\ref{tab:persistence-score} and~\ref{tab:persistence-aa}). The enrichment is therefore not a property of every geometric attention.

Within OA1, the agreement of each map with that of the reference model tracks sequence recovery across the five training fractions ($r = 0.997$). Recovery alone, however, does not determine the maps. OA1 trained from scratch on all clusters recovers the same 46\,\% as the reference model, which was trained from a ProteinMPNN checkpoint, but its map agrees with the reference at only 0.78, below the between-seed agreement of 0.94--0.97.
Models with equal recovery can therefore differ in the geometric patterns of their attention scores.

Taken together, the residue-type enrichment is the most robust feature of the attention of OA1. It persists across cutoff radius, checkpoint noise and training fraction, and PT reproduces it where IPA does not. The geometric fine structure is less robust, and the agreement of the maps depends on the training protocol even at equal recovery. The maps of an attention score are therefore properties of a trained model, and they must be verified for each model. This is the purpose of an explicit, geometrically grounded attention.

\section{Discussion}
Sequence recovery and structural agreement assess the outputs of protein design models, but do not reveal which backbone features inform their predictions. We addressed this by introducing Orbital Attention (OA), an attention mechanism whose score is an explicit, invariant function of distance and direction in the local frame of the attending residue. Incorporating OA into ProteinMPNN \citep{dauparas2022proteinmpnn} (OA3) improved sequence recovery, whereas refolding performance was lower, showing that these metrics can rank models differently.

We analyzed a single-layer variant, OA1, whose attention score is computed from the initial edge embedding, which carries only the backbone geometry and sequence separation of each pair. Its attention developed reproducible directional preferences concentrated around the C$\beta$ direction of the attending residue, at distances associated with side-chain contacts. Perturbing the attention weights reduced sequence recovery, showing that the predictions depend on them. The non-self attention budget of a layer, however, did not predict how strongly perturbing it reduced recovery. Together, these findings show that explicit geometric attention reveals reproducible patterns in an attention on which the predictions depend, which performance metrics alone cannot show.

The budget-weighted score was also elevated for several residue-type combinations associated with hydrophobic packing, electrostatic interactions and polar contacts. Since residue identity does not enter the score, these enrichments reflect associations between residue types and backbone geometry, and not recognition of chemical interactions. They may also reflect burial and secondary structure, which we did not separate from pairwise geometry. The disulfide analysis shows how much of such a correspondence the input geometry can supply. At matched C$\alpha$--C$\alpha$ distance, annotated cysteine pairs had higher scores than non-annotated pairs, but matching on the C$\beta$--C$\beta$ distance removed this difference. Only a small residual association with the annotation remained after matching also on the neighbor count of the attending residue. Most of the apparent correspondence with disulfide bonds was therefore present in the input geometry.

The comparison with other geometric attention suggests that the parameterization of the score influences which patterns can be recovered. The Platonic Transformer \citep{islam2025platonic} reproduced the residue-type maps of OA1, whereas Invariant Point Attention (IPA) \citep{jumper2021alphafold} did not. One possible explanation is that the angular dependence of the Platonic Transformer varies with the residue pair, whereas a single IPA layer gives all residues the same query and key points. This explanation predicts that an IPA layer with points predicted from the edge acquires the maps, and that a Platonic Transformer without edge conditioning loses them. Agreement with OA1, high or low, does not show whether either architecture has a reproducible pattern of its own.

More broadly, this work establishes a systematic approach to analyzing geometric representations in protein design models. By combining tests of reproducibility, controlled perturbations, geometric characterization, comparisons with independent structural annotations and cross-architecture analysis, our framework distinguishes patterns that are consistently represented, features on which predictions depend, and correspondences that can be explained by information already present in the input. These distinctions are important because no single analysis establishes that a model has learned a particular structural relationship or uses it to make predictions. Although demonstrated here for the encoder of ProteinMPNN with OA, this approach can be applied to other models operating on geometric graphs with local frames. More generally, it provides a way to move beyond evaluating model outputs towards systematically examining the structural representations underlying their predictions.

\bibliographystyle{unsrtnat}
\bibliography{bibliography}

\clearpage

\newpage
\section*{RESOURCE AVAILABILITY}

\subsection*{Lead contact}
Requests for further information and resources should be directed to and will be fulfilled by the lead contact, Thomas Lemmin (thomas.lemmin@unibe.ch).

\subsection*{Data and code availability}
\begin{itemize}
    \item All original code has been deposited at GitHub under the url \url{github.com/ibmm-unibe-ch/pmpnn-oa} and is publicly available as of the date of publication.
    \item Any additional information required to reanalyze the data reported in this paper is available from the lead contact upon request.    
\end{itemize}

\section*{ACKNOWLEDGMENTS}
This work was funded by the Swiss National Science Foundation (SNSF) via grant PCEFP3 194606. The authors thank all members of the lab for their support.

\section*{AUTHOR CONTRIBUTIONS}
Conceptualization, A:G.; methodology, A.G.; investigation, A.G..; writing-–original draft, A.G. and T.L.; writing-–review \& editing, A.G. and T.L.; funding acquisition, T.L.; resources, T.L.; supervision, T.L.

\section*{DECLARATION OF INTERESTS}
The authors declare no competing interests.

\section*{DECLARATION OF GENERATIVE AI AND AI-ASSISTED TECHNOLOGIES}

During the preparation of this work, the author(s) used Claude in order to implement the code and draft the paper. After using this tool or service, the author(s) reviewed and edited the content as needed and take(s) full responsibility for the content of the publication.

\clearpage

\appendix
\setcounter{page}{1}
\renewcommand{\thepage}{A\arabic{page}}
\renewcommand{\theequation}{A\arabic{equation}}

\section{Methods}
\subsection*{Model and scored quantity}
\label{subsec:graph}

The graph, the edge features and the message passing follow ProteinMPNN
\citep[Supplementary Materials]{dauparas2022proteinmpnn}. Each node is one
residue, and each residue connects to the $k = 48$ residues nearest to it in
C$\alpha$--C$\alpha$ distance. The edge features hold the distances between the
backbone atoms N, C$\alpha$, C, O and the virtual C$\beta$ of the two residues,
together with their separation in the sequence, so the encoder reads the
backbone geometry alone. The attention kernel multiplies the Bessel radial basis by a polynomial
envelope of order $p = 5$ \citep{gasteiger2020dimenet}, which goes to zero at
the cutoff radius $r_c$; an edge with $d_{ij} \geq r_c$ has a pre-score of zero
and the softmax masks it.

For each residue $i$ we build an orthonormal right-handed frame
$\mathcal{F}_i = [\mathbf{e}_1^i \; \mathbf{e}_2^i \; \mathbf{e}_3^i] \in SO(3)$
from its backbone atoms \citep{ingraham2019generative}. From the two unit
vectors
\begin{equation}
  \mathbf{b}_i
  = \frac{\mathbf{x}_{C\alpha_i} - \mathbf{x}_{N_i}}
         {\lVert \mathbf{x}_{C\alpha_i} - \mathbf{x}_{N_i} \rVert},
  \qquad
  \mathbf{c}_i
  = \frac{\mathbf{x}_{C_i} - \mathbf{x}_{C\alpha_i}}
         {\lVert \mathbf{x}_{C_i} - \mathbf{x}_{C\alpha_i} \rVert},
  \label{eq:frame_vecs}
\end{equation}
the axes are $\mathbf{e}_1^i = \mathbf{b}_i$,
$\mathbf{e}_2^i = (\mathbf{b}_i \times \mathbf{c}_i) /
 \lVert \mathbf{b}_i \times \mathbf{c}_i \rVert$ and
$\mathbf{e}_3^i = \mathbf{e}_1^i \times \mathbf{e}_2^i$
\label{eq:frame_axes}. We express the displacement of an edge in the frame of
its source residue,
\begin{equation}
  \mathbf{r}^{\mathrm{loc}}_{ij}
  = \mathcal{F}_i^{\top}
    \bigl( \mathbf{x}_{C\alpha_j} - \mathbf{x}_{C\alpha_i} \bigr),
  \label{eq:local_disp}
\end{equation}
which is invariant to a global rotation and to a translation of the protein.
Its spherical coordinates are the distance $d$, the polar angle $\theta$ and
the azimuthal angle $\varphi$.

\label{sec:methodology:budget}
We read the attention of a frozen model through a score on each edge. For a
directed edge $i \to j$,
\begin{equation}
  \log \mathrm{score}_{ij}
  = \bigl(1 - \alpha_{\mathrm{self},\,i}\bigr) \cdot \log \eta_{ij},
  \qquad
  \eta_{ij}
  = \frac{\alpha_{ij}}
         {\bigl(1 - \alpha_{\mathrm{self},\,i}\bigr) \big/
          K_{\mathrm{non\text{-}self},\,i}},
  \label{eq:log_score}
\end{equation}
where $\eta_{ij}$ is the enrichment of $\alpha_{ij}$ over an equal share of the
non-self budget among the $K_{\mathrm{non\text{-}self},\,i}$ valid non-self
neighbours of residue $i$. The budget enters as an exponent, so a residue that gives almost all of its
attention to its self-edge makes a small contribution to the aggregate maps.
Under exactly uniform non-self attention $\eta_{ij} = 1$ and the score is
zero for every residue whatever $K_{\mathrm{non\text{-}self},\,i}$, so the
baseline against which the maps are read does not depend on the neighbour
count. The attainable range does: the enrichment is taken against that
residue's own uniform share, so $\eta_{ij}$ is bounded above by
$K_{\mathrm{non\text{-}self},\,i}$, equal scores from residues of differing
neighbour count are not equally extreme, and comparisons that pool edges
across such residues are matched on the neighbour count where that matters.

\subsection*{Model training}
\label{subsec:training}

\paragraph{Data.}
\label{subsec:data}
We use the multi-chain training set of ProteinMPNN
\citep{dauparas2022proteinmpnn}\footnote{\url{https://files.ipd.uw.edu/pub/training_sets/pdb_2021aug02.tar.gz}}:
biological assemblies from the PDB as of 2 August 2021, solved by X-ray
crystallography or cryo-EM to better than $3.5$~\AA, with sequences clustered
at $30\%$ identity. We keep its split into training ($23\,358$ clusters),
validation ($1\,464$) and test ($1\,539$) clusters.

The geometric claims of this paper apply to the distribution of backbone
geometries of folded proteins, and this dataset is the sampling frame that
stands in for it. We chose that frame because it is the training set of the
model this work modifies, so a comparison between architectures holds the data,
the splits and the objective fixed, and because its clustering keeps the
held-out clusters remote in sequence from the training clusters.

\paragraph{Implementation.}
\label{subsec:implementation}
Our code starts from the ProteinMPNN implementation
\citep{dauparas2022proteinmpnn} at commit
\texttt{8907e66}\footnote{\url{https://github.com/dauparas/ProteinMPNN/commit/8907e6671bfbfc92303b5f79c4b5e6ce47cdef57}},
adapted with the assistance of Claude Code (Anthropic). We train all models
with PyTorch~2.10.0 (CUDA~12.8 build) under Python~3.11.

\paragraph{Objective.}
Each model trains on the objective of ProteinMPNN, unchanged: autoregressive
next-residue prediction, the cross-entropy of the native residue at a position
given the backbone and the residues decoded before it, under a decoding order
drawn at random for each example and with teacher forcing. The objective
therefore acts on the designed residues, and the attention patterns analysed
here are a by-product of it.

\paragraph{Optimisation.}
All models share one optimizer and one regularisation setting: the Noam
schedule \citep{vaswani2017attention} with factor $2$ and $4000$ warm-up steps, Adam \citep{kingma2014adam} with
$\beta_1 = 0.9$, $\beta_2 = 0.98$ and $\varepsilon = 10^{-9}$, a dropout rate
of $0.1$, a label-smoothing value of $0.1$, and Gaussian backbone noise of
$\sigma = 0.2$~\AA{} during training. Training stops early when the validation
loss stays level for $20$ epochs, and we keep the checkpoint of the epoch with
the smallest validation loss, a choice that the validation clusters alone
decide. We train each model and each condition with three random seeds, and the
two baselines below once. Every value above comes from the ProteinMPNN
reference implementation and we keep it for all models; the Supplementary
Information lists the settings of the attention module, which we fixed before
training, and the cutoff radius appears below as a sweep of conditions.

\paragraph{Training protocols.}
From-checkpoint training initialises the encoder and the decoder from a
published ProteinMPNN checkpoint, taken from the repository at the commit
above, and runs for up to $150$ epochs over all the training samples per
epoch. The main results use the vanilla checkpoint with $k = 48$ and
$\sigma = 0.20$. Two sweeps use this protocol: the first varies the attention
cutoff radius over $8$, $10$, $12$, $14$ and $16$~\AA, and the second varies
the initialisation checkpoint over $k = 48$ with $\sigma = 0.02$, $0.10$ and
$0.30$, against the reference $\sigma = 0.20$. From-scratch training
initialises all weights at random and runs for up to $200$ epochs of
$10\,000$ samples. The data-fraction study sorts the training clusters by
number of members, keeps the $10\%$, $20\%$, $40\%$, $80\%$ or $100\%$ with the
smallest membership, and trains each fraction from scratch.

\paragraph{Geometric-attention baselines.}
\label{subsec:baselines}
Two single-layer encoders replace the spherical-harmonic score with another
geometric attention: Invariant Point Attention (IPA)
\citep{jumper2021alphafold} and the tetrahedral attention of the Platonic
Transformer \citep{islam2025platonic}. We train one model of each from scratch,
under the from-scratch protocol with a cap of $100$ epochs, shared exactly by
the two. The validation loss and accuracy of both runs became level, and both
reached the cap before the early-stopping criterion applied, so their absolute
values stand apart from the other conditions and we read the comparison between
the two alone. These two models appear only in the persistence analysis.

\subsection*{Evaluation}
\label{subsec:design}

\paragraph{Evaluation subsets.}
\label{subsec:subsets}
We build three evaluation subsets from the chains of the test clusters. For
each chain we take the first assembly that holds it, from the
biological-assembly metadata of the dataset, and expand that assembly into its
chain copies with the stored symmetry transforms. A chain is a \emph{monomer}
when this gives one copy, a \emph{homomer} when it gives several copies of one
sequence, and a \emph{heteromer} when at least two copies differ in sequence.
The generation loader uses the same assembly selection, so a chain's label
matches the input the model receives. We remove the chains
of the excluded clusters and the assemblies outside the residue-count limits,
and from those that remain we sample $500$ chains for each label with a fixed
random seed. The monomer subset gives the main results and the other two the
multimer results.

\paragraph{Design metrics.}
We generate one sequence per structure by autoregressive sampling in a random
decoding order at temperature $\tau = 0.1$, and record the negative
log-likelihood score and the native sequence recovery on the designed
positions. We fold each designed sequence with Boltz~2 (commit \texttt{b1ebfc4}) \citep{wohlwend2024boltz1, passaro2025boltz2} and an
empty MSA, so the prediction uses the single sequence, and compare it with the
native structure using US-align (release 20260527) in TM-score mode \citep{zhang2004tmscore, zhang2005tmscore, zhang2022usalign}. We fold the native sequence of each test structure by the same procedure, as
a self-consistency check of the predictor, and report each metric for all
structures and then for those whose native TM-score is above $0.5$ and at or
below $0.5$.

\paragraph{Attention ablations.}
\label{subsec:ablations}
Four interventions modify the forward pass at generation time, and the weights
stay frozen. The first three replace the attention output of the selected
encoder layers, in the same way for autoregressive sampling and for
teacher-forced scoring. \emph{Uniform attention} keeps the self-attention weight of each residue and
gives the remaining mass in equal parts to the other valid neighbours, which
removes both the attended neighbour and the shape of the distribution.
\emph{Permuted attention} keeps the self-attention weight and the multiset of
non-self weights but assigns those weights at random to the other valid
neighbours, with a new permutation at each forward pass, which removes the
attended neighbour alone. \emph{Isotropic attention} sets the degree gate of each spherical-harmonic
degree $\ell \geq 1$ to zero and keeps the gate of $\ell = 0$, which leaves the
score a function of the C$\alpha$--C$\alpha$ distance; it applies to the OA
models, which hold the degree gate.
\emph{Fixed sequence offset} sets the offset $i - j$ of the positional
embedding of each edge to $6$, the long-range cut of the residue-type analyses
below; that embedding is part of the shared edge features, which feed the message
passing and the decoder as well as the score, so a model with uniform
aggregation also loses recovery under it. This last ablation applies to all
four architectures. We report the score and the recovery under each intervention for seed 0 of
each architecture over the same $500$ backbones; \emph{Vanilla} has one seed.

\subsection*{Encoder statistics, maps and spectral analysis}
\label{subsec:analysis}

\paragraph{Per-edge quantities.}
One forward pass per test structure stores, for each encoder layer and each
valid edge, the attention weight $\alpha_{ij}$, the self-attention weight
$\alpha_{\mathrm{self},\,i}$, the non-self budget, the score of
Equation~\eqref{eq:log_score}, the backbone atoms of the neighbour residue in
the local frame of the source residue, and, for the OA models, the
spherical-harmonic coefficients of the edge. From
$\mathbf{r}^{\mathrm{loc}}_{ij}$ with unit vector
$(\hat{r}_1, \hat{r}_2, \hat{r}_3)$ we obtain
$d = \lVert \mathbf{r}^{\mathrm{loc}}_{ij} \rVert$,
$\theta = \arccos(\hat{r}_1)$ and
$\varphi = \mathrm{atan2}(\hat{r}_2, \hat{r}_3)$. Each edge also keeps the
identifier of its two residues and of its protein.

\paragraph{Maps.}
Each map uses the non-self edges with $4 \leq d < 12$~\AA{} and shows the mean
of $s_{ij} = \log_2 \mathrm{score}_{ij}$ per bin, which we accumulate with NumPy~1.24.0. A bin holding fewer than $n_{\min}$ edges stays undefined and appears in
grey, and the display range is $\pm 1$ in $\log_2$ units.
Three families of maps follow, each with the three two-dimensional panels
$(d, \theta)$, $(d, \varphi)$ and $(\theta, \varphi)$. The geometric maps use
all non-self edges ($|i - j| \geq 1$), with $32$ equal bins in $d$ over
$4$--$12$~\AA, $24$ bins in $\theta$ over $[0, \pi]$ and $36$ bins in $\varphi$
over $[-\pi, \pi]$ at $n_{\min} = 30$, and this family also has an uncentred one-dimensional distance profile. The
amino-acid-pair maps use the edges with $|i - j| \geq 6$, with $16$, $12$ and
$18$ bins on the same ranges; each cell holds the contrast $\Delta$ of
Equation~\eqref{eq:delta} and needs $20$ edges in each of its four groups. The
amino-acid heatmaps use the same edges in four equal distance bins, with a $20 \times 20$ grid over the attending type and the attended type per
bin and layer at $n_{\min} = 10$.

We also show each two-dimensional panel with its additive row and column
effects removed by an iterative mean polish. The polish subtracts the grand mean, then the row means and the column means
in turn, and stops when the largest correction of each kind falls below
$10^{-9}$ or after $100$ iterations. It passes over the empty bins, so it stays
exact on an incomplete grid. For a pair map we prune the grid first, emptying a row or a
column that holds fewer than three valid bins and repeating that step until the
grid is stable; the centred figure ($\tilde{\Delta}$,
Equation~\eqref{eq:delta_tilde}) shows those cells in grey and the uncentred
figure keeps their values.

\paragraph{Spectral analysis.}
\label{subsec:spectral}
For the OA models we centre each spherical-harmonic coefficient of the non-self
edges, divide each degree block by its root-mean-square value, and compute a
PCA of the standardised coefficients with scikit-learn~1.7.2, keeping five
components. We report the explained variance of each component and its degree
composition, and show the edges in
the space of the first four components, coloured by class of sequence
separation; the scatter panels use a fixed random subsample of $50\,000$
edges. Each component defines a mode: we scale its loadings by the square root of
its variance, return them to raw units, set the degree $\ell = 0$ to zero, and
contract them with the real spherical harmonics on a $100 \times 200$ grid in
$(\theta, \varphi)$ computed with e3nn~0.5.0. We show the modes and the mean
field in a Mollweide projection at five steps between $-2$ and $+2$ standard
deviations. We also report the power $P_\ell = \sum_m c_{\ell m}^2$ of each degree and the
anisotropic fraction $\sum_{\ell \geq 1} P_\ell / \sum_{\ell \geq 0} P_\ell$ per
edge, in the six classes of sequence separation
$|i - j| = 1, 2, 3, 4, 5, \geq 6$. As a control we place a randomly initialised OA module in the
\textit{Vanilla} ProteinMPNN checkpoint and analyse it in the same way, so any
structure it shows comes from the edge embeddings. We compute the plotted quantities with NumPy,
draw the plots with Matplotlib~3.10.8 and assemble the panels with
Inkscape~1.4.4.

\subsection*{Statistics and reproducibility}
\label{subsec:framework}

\paragraph{Design, replicates and sample sizes.}
A training replicate is one model initialised and trained on its own, and
seeds are never pooled. We report each design metric per model and per seed, as
a mean $\pm$ one standard deviation over the $500$ backbones of a subset, with
the quartiles in the Supplementary Information. The attention analyses read the
frozen models on the same $500$ monomer structures, and the ablations are the one 
intervention. An association between the attention and the residue types is 
therefore a correlation between the learned geometry and the chemistry of the 
native structure.

\paragraph{Response, strata and resampling unit.}
The response is $s_{ij}$ for one directed edge of one encoder layer, and we
report the edge counts per stratum with each map and table. Zero is the equal-share level, since a uniform non-self distribution gives
$s_{ij} = 0$, and the weights of a residue sum to its budget, so a map shows
the redistribution of a fixed budget. A stratum is a cell of a binned grid, a pair of residue types, a distance
shell, or a combination of these; the geometric analyses use all non-self edges
and the residue-type analyses the edges with $|i - j| \geq 6$. Edges of one residue, and residues of one
protein, share a structural context, so the protein is the resampling unit and
every interval in this paper comes from a cluster bootstrap over proteins. The
rank-based tests and the bootstrap intervals below hold for a response of any
distribution.

\paragraph{Estimands.}
We test four quantities against zero and describe one. Q0 is the mean score
of a region of the local frame, against the equal share. Q1 and Q3 are the
departure of a cell from an additive prediction obtained by mean polish:
$\mu + \mathcal{M}_1(x) + \mathcal{M}_2(y)$ over the two coordinates of a panel,
and $\mu + \alpha_a + \beta_b$ over the attending type $a$ and the attended type
$b$ of a heatmap within one distance shell. A residue-type pair whose term
exceeds that prediction is \emph{enriched}, and we group such pairs into residue
sets by inspection of the heatmaps. Q4 asks where in the frame a pair of sets
$A$, $B$ from Q3 is enriched, through the two contrasts
\begin{align}
  \Delta(x, y)
  &= \bar{s}_{A \to B} - \bar{s}_{A \to \lnot B}
   - \bar{s}_{\lnot A \to B} + \bar{s}_{\lnot A \to \lnot B},
  \label{eq:delta}\\
  \tilde{\Delta}(x, y)
  &= \Delta(x, y) - \bigl[ \mu + \mathcal{M}_1(x) + \mathcal{M}_2(y) \bigr],
  \label{eq:delta_tilde}
\end{align}
of which the first removes the effects of the attending and attended sets and
the second also the marginal trends of the pair along the two coordinates. Q2,
the angular fields, we describe: part of their structure can come from the
architecture instead of the training, which is what the untrained control
measures.

\paragraph{Bootstrap and decision rule.}
One cluster bootstrap over proteins with $B = 5000$ replicates serves every
map. A replicate draws $P = 500$ proteins with replacement, keeps all edges of
each protein drawn, and recomputes every grid together with its
double-centring. We spawn the replicate seeds from one root seed with the NumPy
seed-sequence generator and run them in parallel batches with joblib~1.5.3. Per cell we take the $2.5$th and
$97.5$th percentiles and the fraction of replicates in which the cell is
estimable, report a cell when that fraction is $95\%$ or more, and show the
others in grey. We mark a cell as positive when its interval lies above zero
and as negative when it lies below, which is the one-sided test of Q0, Q1, Q3
and Q4 at $\alpha = 0.025$ per cell. We apply that rule to each cell on its
own, without a multiplicity correction across the map: the cells of a map are a
spatial field, so we read the size and the contiguity of a marked region.

\paragraph{Comparison of two architectures.}
To compare two architectures that share an initialisation and a training
protocol, we average each metric over the three seeds of one architecture
inside each backbone, which gives one paired value per backbone, and compare
the $\sim\!500$ matched pairs with a two-sided Wilcoxon signed-rank test
(SciPy~1.15.0). We report the median of each architecture, the median of the
per-backbone differences and the exact $p$ value, for all backbones and for the
two native-TM subsets. The test compares two seed ensembles on the same backbones, and the per-seed
spread reports the variability between training seeds.

\paragraph{Persistence of the maps across conditions.}
\label{subsec:persistence}
We assess robustness on the attention output, which two sets of weights can
share. The reference is seed 0 of \textit{OA1} at encoder layer
1, and we compare three families of maps with the same map of that model: the
three geometric panels, the three double-centred geometric panels, and the
double-centred amino-acid heatmap per distance shell, each with the binning and
minimum counts of the encoder analysis section. The Pearson coefficient
$\hat{\rho}$ between the cell values measures whether two maps vary together,
and the sign-matched Jaccard index
\begin{equation}
  J = \frac{\bigl|\{\, c \in U : \text{same sign in both maps} \,\}\bigr|}{|U|},
  \label{eq:jaccard}
\end{equation}
with $U$ the cells marked in at least one map, measures whether they mark the
same cells. We report $J$ in the Supplementary Information.

Each model receives its own bootstrap of $B = 2000$ replicates, seeded from one
root seed so that the two models in a comparison are resampled independently.
The shared domain $\mathcal{D}$ holds the cells estimable in $95\%$ or more of
the replicates of both models, and we report a comparison when it holds five
cells or more, which the two smallest cutoff radii and the outer residue-type
shells fail. For the interval on $\hat{\rho}$ we pair replicate $k$ of one model
with replicate $k$ of the other, which the independence of the two streams
allows, and compute $\rho^{*}_{k}$ over the cells estimable in both. Replicate
cells are noisier, so $\rho^{*}_{k}$ falls below $\hat{\rho}$ by regression
dilution and a percentile interval would carry that shift; we therefore use the
basic (pivotal) interval
$[\, 2\hat{\rho} - q^{*}_{0.975},\; 2\hat{\rho} - q^{*}_{0.025} \,]$
\label{eq:basic_ci}
from the percentiles of $\rho^{*}_{k}$, clipped to $[-1, 1]$ and extended to
$\hat{\rho}$ when the clip would exclude it. Both corrections truncate at a
boundary, so the reported intervals are usually degenerate and the comparison
between conditions rests on the point estimates.

We read an agreement against two reference levels computed in the same way: the
upper level between the seeds of the reference model, and the lower level
between the reference and the untrained OA module. We report a condition that reaches the upper level as persistent, one that
falls to the lower level as a failure to persist, and a value between the two as intermediate. Each condition row holds one model, seed 0 of that condition, and the reference rows
give the contribution of the seed. The two baselines of enter as trained geometric attentions that use
another score. In the IPA control the node embeddings entering the single layer
are zero, as in each first layer of the ProteinMPNN encoder, so its query and
key points are the same for every residue.

\paragraph{Disulfide-bond discrimination.}
\label{subsec:ssbond}
The cysteine pair carries an independent label, and we test it against that
label for seeds 0, 1 and 2 of \textit{OA1} at layer 1. We
label a Cys--Cys pair \emph{annotated} when it appears as an SSBOND record of
its own PDB entry, matched on the author-assigned residue identifiers, and
read each entry whole so the data hold the intra-chain and the inter-chain
records. A pair is \emph{non-annotated} when the entry holds no such record for it, a
class that also contains reduced and metal-coordinating cysteines. The 1{,}500 structures are the full multi-chain PDB entries of the test-set
structures. This analysis reads complete entries where
the design metrics read the $500$ sampled single chains, and both sets come from
the same test clusters.
We keep the pairs with $|i - j| \geq 6$ in the concatenated chain order and
exclude the inter-chain pairs adjacent across a chain junction, where that
separation follows the order of the file. We average the two directed edges of a
pair into one undirected pair over $d(\mathrm{C}\alpha)$, $d(\mathrm{C}\beta)$,
the neighbour count $n$ and the score, and
mark it annotated when either direction carries the record,
so the pair is the unit of analysis. Here $n$ is the number of non-self
neighbours of the attending residue, so the average of a pair is the average
over its two directions, as for the score itself.

We compare the annotated pairs with three classes: the non-annotated Cys--Cys
pairs; the pairs in which both residues are of another type, drawn from up to $500$
non-self non-cysteine edges per entry in one fixed draw and then sampled without
replacement to the per-stratum counts of the non-annotated class, which makes
the two comparisons equally precise; and
$-d(\mathrm{C}\beta)$, the negative virtual C$\beta$--C$\beta$ distance, used
as a predictor in place of the score, which is free of the model and of the
seed but is an input feature of the score and therefore a ceiling on what the
score recovers from geometry. We stratify each comparison on
$d(\mathrm{C}\alpha)$, on $d(\mathrm{C}\beta)$, on $n$, or on two or three of
these axes together. We match on $n$ because it is the denominator of the
per-neighbour baseline the score is read against, so a class that differs from
the annotated pairs in neighbour count alone would separate on crowding, at no
difference in geometry and none in residue type. The non-cysteine comparison
accordingly runs matched on $(d(\mathrm{C}\alpha), n)$, on
$(d(\mathrm{C}\beta), n)$, on $(d(\mathrm{C}\beta), d(\mathrm{C}\alpha))$ and on
$(d(\mathrm{C}\beta), d(\mathrm{C}\alpha), n)$, and the step from the third of
these to the fourth is what matching on the neighbour count alone changes. We
stratify over the range the two classes share on every axis, the intersection of
their $0.5$th--$99.5$th percentile ranges. We cut that range at quantiles of the
rarer class into $\lfloor n_{\min}/25 \rfloor$ bins on one axis, and for $D$ axes
together we reduce the bins per axis to $(n_{\min}/25)^{1/D}$, where $n_{\min}$
is the pair count of that class inside the shared range, so a stratum or a cell
holds about $25$ of those pairs. Each table reports the realised counts, and
where a cell of the candidate pool holds fewer edges than the match asks for we
take every edge it has. We analyse a sampled class in the strata of the
comparison for which it stands. We also reverse the roles of the non-cysteine
comparison and read the non-annotated Cys--Cys pairs against the same draw at the
same strata, which the draw already matches, so that comparison separates what
the score carries about cysteine pairs as such from what it carries about the
bond. The $|i - j| \geq 6$ filter is the one constraint on the sequence
separation.

Inside a stratum, discrimination is the AUROC, the Mann--Whitney $U$ statistic
on the scale $[0, 1]$, and the effect size $\Delta$ is the difference in the
mean $\log_2$ score, a distance in \AA{} for $-d(\mathrm{C}\beta)$. We pool the strata with weights $n_{\mathrm{SS}} n_{\mathrm{other}}$ for the
AUROC, which is a van Elteren (stratified Wilcoxon) test under Mantel--Haenszel
weighting \citep{landis1978average}, and $\Delta$ with the harmonic mean of the two counts,
$2/(1/n_{\mathrm{SS}} + 1/n_{\mathrm{other}})$. Each pooled value carries a
$95\%$ percentile interval over $5\,000$ bootstrap resamples of PDB entries with
the strata held fixed; we use percentile intervals here because the statistic
is bounded and its bootstrap distribution is skewed towards the ceiling, and we
make the matched draw once, before the bootstrap.

\paragraph{Null results.}
We report an unmarked cell, an interval that holds zero, or a pooled AUROC
near $0.5$ as no credible evidence of an effect at the precision available. The
comparison class at matched geometry also holds bonds without an SSBOND record,
so each such value is a lower bound on the separation against a clean label.

\clearpage
\listson
\setcounter{page}{1}
\renewcommand{\thepage}{S\arabic{page}}
\renewcommand{\thealgorithm}{S\arabic{algorithm}}
\renewcommand\thefigure{S\arabic{figure}}
\renewcommand\thetable{S\arabic{table}}
\setcounter{figure}{0}
\setcounter{table}{0}
\titleformat*{\section}{\centering\Large\bfseries}
\begin{center}
\section*{
    Supplementary Materials for \\ 
    Mapping geometric attention in protein design with Orbital Attention
}
Axel Giottonini$^{1,2}$, Thomas Lemmin$^{1,3}$
\begin{enumerate}
    \item \small Institute of Biochemistry and Molecular Medicine, University of Bern, Bühlstrasse 28, 3012 Bern, Switzerland
    \item \small Graduate School for Cellular and Biomedical Sciences, University of Bern, Mittelstrasse 43, 3012 Bern, Switzerland
    \item \small Department of Digital Medicine, University of Bern, Murtenstrasse 31, 3008 Bern
\end{enumerate}
\end{center}

\renewcommand{\listalgorithmname}{Supplementary Algorithms}
\listofalgorithms

\renewcommand{\listfigurename}{Supplementary Figures}
\listoffigures

\renewcommand{\listtablename}{Supplementary Tables}
\listoftables

\clearpage
\begin{algorithm}
\caption[Orbital Attention]{
    \textbf{Orbital Attention}
}
\label{alg:orbital_attention}
\begin{algorithmic}[1]
\Require for each edge $(i,j)\in\mathcal{E}$:
         $\mathbf{b}_{ij} \in \mathbb{R}^{N_r}$,\;
         $\mathbf{Y}_{ij} = \bigl( Y_{\ell m}(\hat{\mathbf{r}}^{\mathrm{loc}}_{ij}) \bigr)_{\ell m} \in \mathbb{R}^{N_{\mathrm{SH}}}$,\;
         $\mathbf{h}_{ij} \in \mathbb{R}^{d_h}$;
         neighbours within the cutoff, $\mathcal{N}(i) = \{\, j : d_{ij} < r_c \,\}$

\State $W_{ij}
       \;\leftarrow\; \mathrm{MLP}_\Psi(\mathbf{h}_{ij})
       \;\in \mathbb{R}^{N_r \times N_{\mathrm{SH}}}$
       \Comment{Spectral kernel}

\State $\mathbf{g}_{ij}
       \;\leftarrow\; \mathrm{MLP}_\sigma(\mathbf{h}_{ij})
       \;\in [0,1]^{L+1}$
\State $\widetilde{W}_{ij,n,\ell m}
       \;\leftarrow\; g_{ij,\ell}\,W_{ij,n,\ell m}
       \quad \forall\,n,\,\ell,\,m$
       \Comment{Degree gating}

\State $c_{\ell m}
       \;\leftarrow\; \displaystyle\sum_{n=1}^{N_r}
       b_{ij,n}\,\widetilde{W}_{ij,n,\ell m}
       \quad \forall\,\ell,\,m$
       \Comment{Radial contraction}

\State $\alpha_{ij}^{\mathrm{pre}}
       \;\leftarrow\; f_{ij}\bigl(\hat{\mathbf{r}}^{\mathrm{loc}}_{ij}\bigr)
       = \displaystyle\sum_{\ell=0}^{L}\sum_{m=-\ell}^{\ell}
         c_{\ell m}\,
         Y_{\ell m}\bigl(\hat{\mathbf{r}}^{\mathrm{loc}}_{ij}\bigr)
       \;\in \mathbb{R}$
       \Comment{Angular projection}

\State $\alpha_{ij}
       \;\leftarrow\;
       \dfrac{\exp\bigl(\alpha_{ij}^{\mathrm{pre}}\bigr)}
             {\displaystyle\sum_{k \in \mathcal{N}(i)} \exp\bigl(\alpha_{ik}^{\mathrm{pre}}\bigr)}$
       \Comment{Softmax over $\mathcal{N}(i)$}

\State \Return $\{\alpha_{ij}\}_{(i,j)\in\mathcal{E}}$
\end{algorithmic}
\end{algorithm}

\clearpage
\begin{figure}
    \centering
    \includegraphics[width=0.9\textwidth]{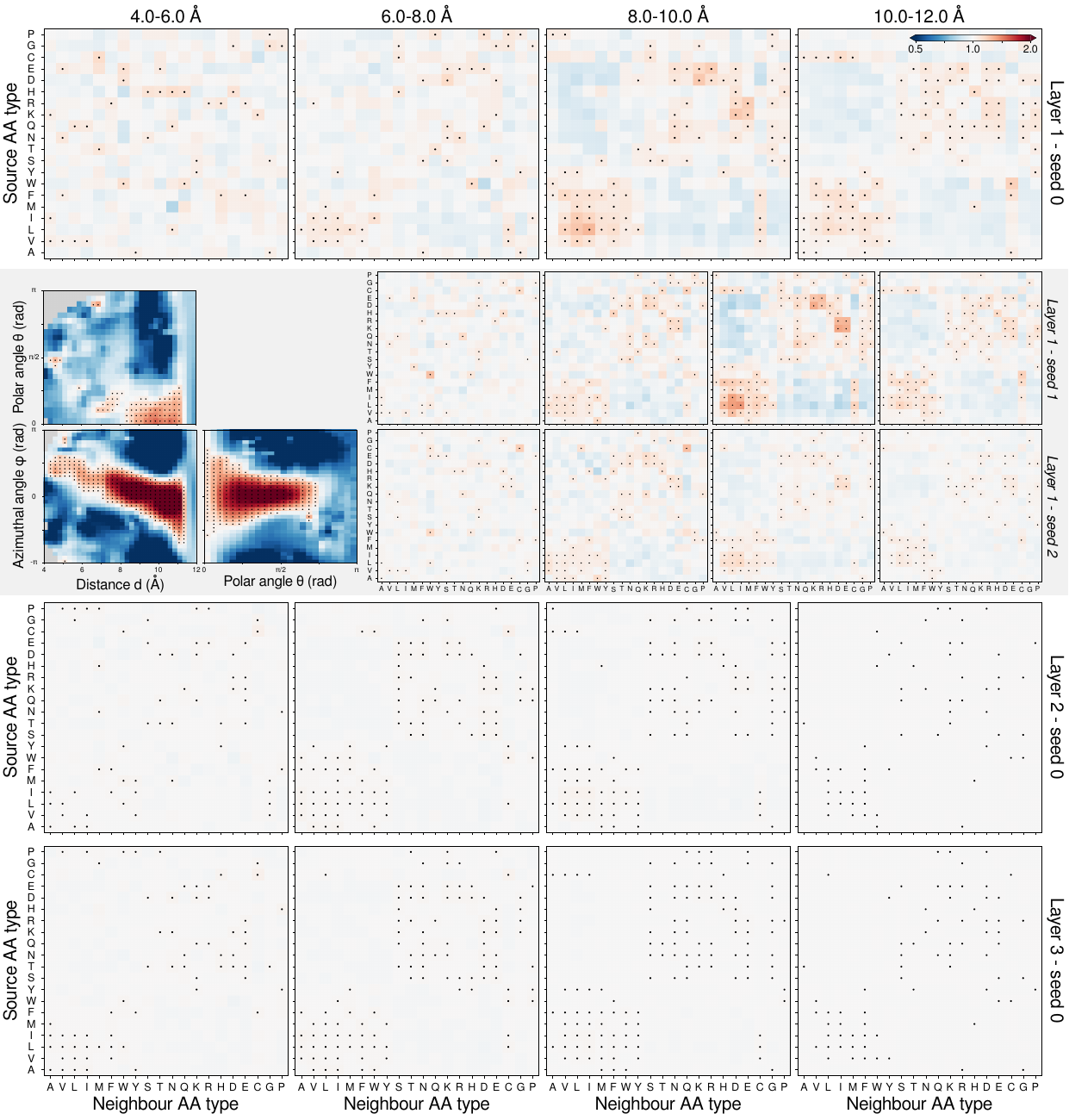}
    \caption[Budget-weighted score for OA3]{
        \textbf{Budget-weighted score for OA3.}
        Columns are uniformly binned C$\alpha$--C$\alpha$ distance ranges;  rows show layers 1 to 3 of the seed 0.
        Each cell is the geometric mean of the score over edges of a given (source, neighbour) type pair. Additive source and neighbour effects are removed within each panel.
        Residue types are sorted by biochemical property.
        Grey inset, left: budget-weighted score of layer 1 (seed 0) as a function of the geometry of all non-self edges ($|i-j|\geq 1$), shown over $(d,\theta)$, $(d,\phi)$ and $(\theta,\phi)$.
        Grey inset, right: residue-type heatmaps of layer 1 for the two other seeds.
        Colormaps are log-scaled and shared across panels.
        Dots: 95\% protein-level bootstrap confidence interval ($B=5000$) entirely above $1\times$ (inset score map) or above the additive background (heatmaps).
        Grey cells: below the eligibility thresholds.
    }
    \label{fig:s1}
\end{figure}

\begin{figure}
    \centering
    \includegraphics[width=0.9\textwidth]{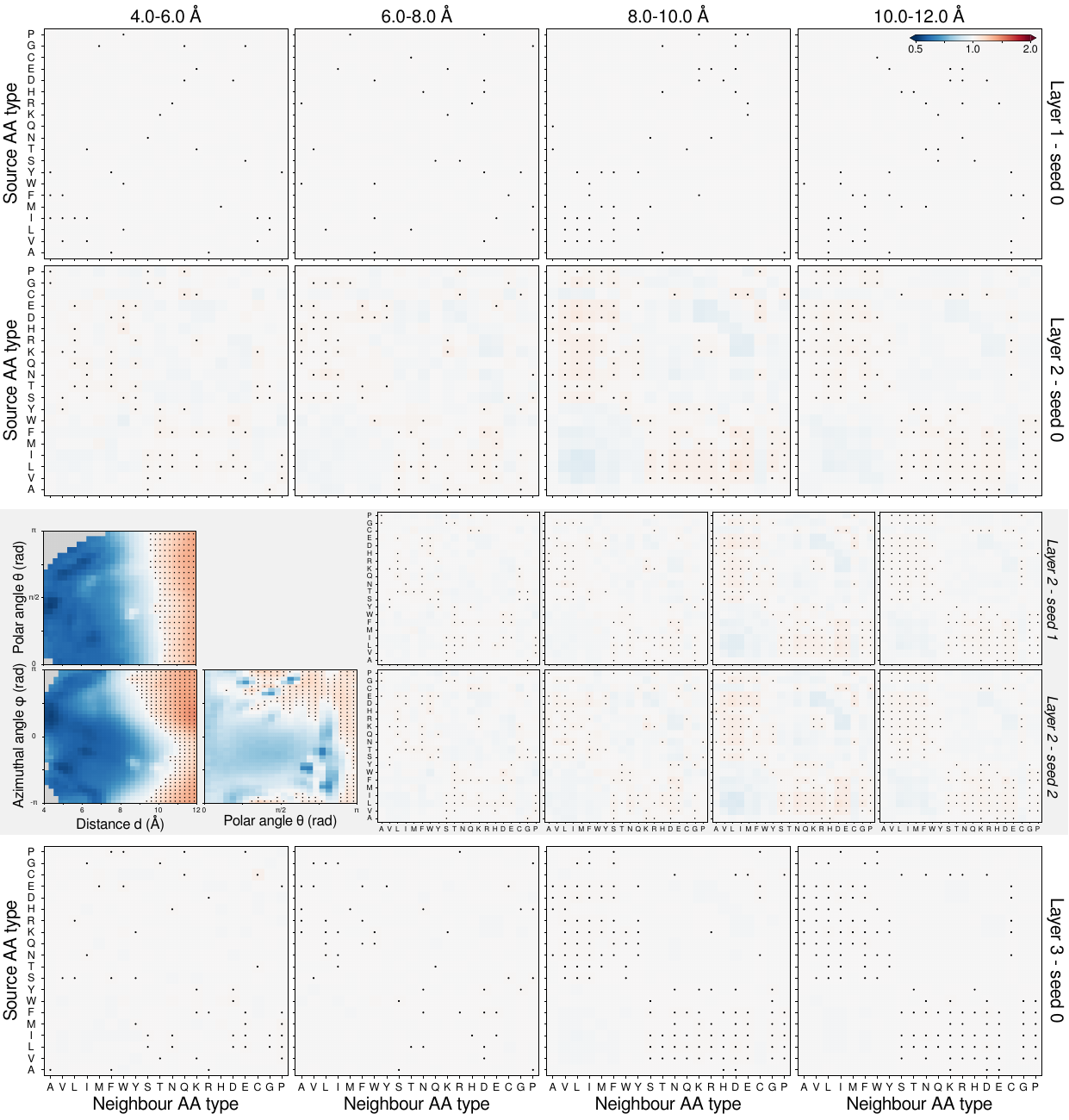}
    \caption[Budget-weighted score for GAT3]{
        \textbf{Budget-weighted score for GAT3.}
        Columns are uniformly binned C$\alpha$--C$\alpha$ distance ranges;  rows show layers 1 to 3 of the seed 0.
        Each cell is the geometric mean of the score over edges of a given (source, neighbour) type pair. Additive source and neighbour effects are removed within each panel.
        Residue types are sorted by biochemical property.
        Grey inset, left: budget-weighted score of layer 2 (seed 0) as a function of the geometry of all non-self edges ($|i-j|\geq 1$), shown over $(d,\theta)$, $(d,\phi)$ and $(\theta,\phi)$.
        Grey inset, right: residue-type heatmaps of layer 1 for the two other seeds.
        Colormaps are log-scaled and shared across panels.
        Dots: 95\% protein-level bootstrap confidence interval ($B=5000$) entirely above $1\times$ (inset score map) or above the additive background (heatmaps).
        Grey cells: below the eligibility thresholds.
    }
    \label{fig:s2}
\end{figure}

\begin{figure}
    \centering
    \includegraphics[width=0.9\textwidth]{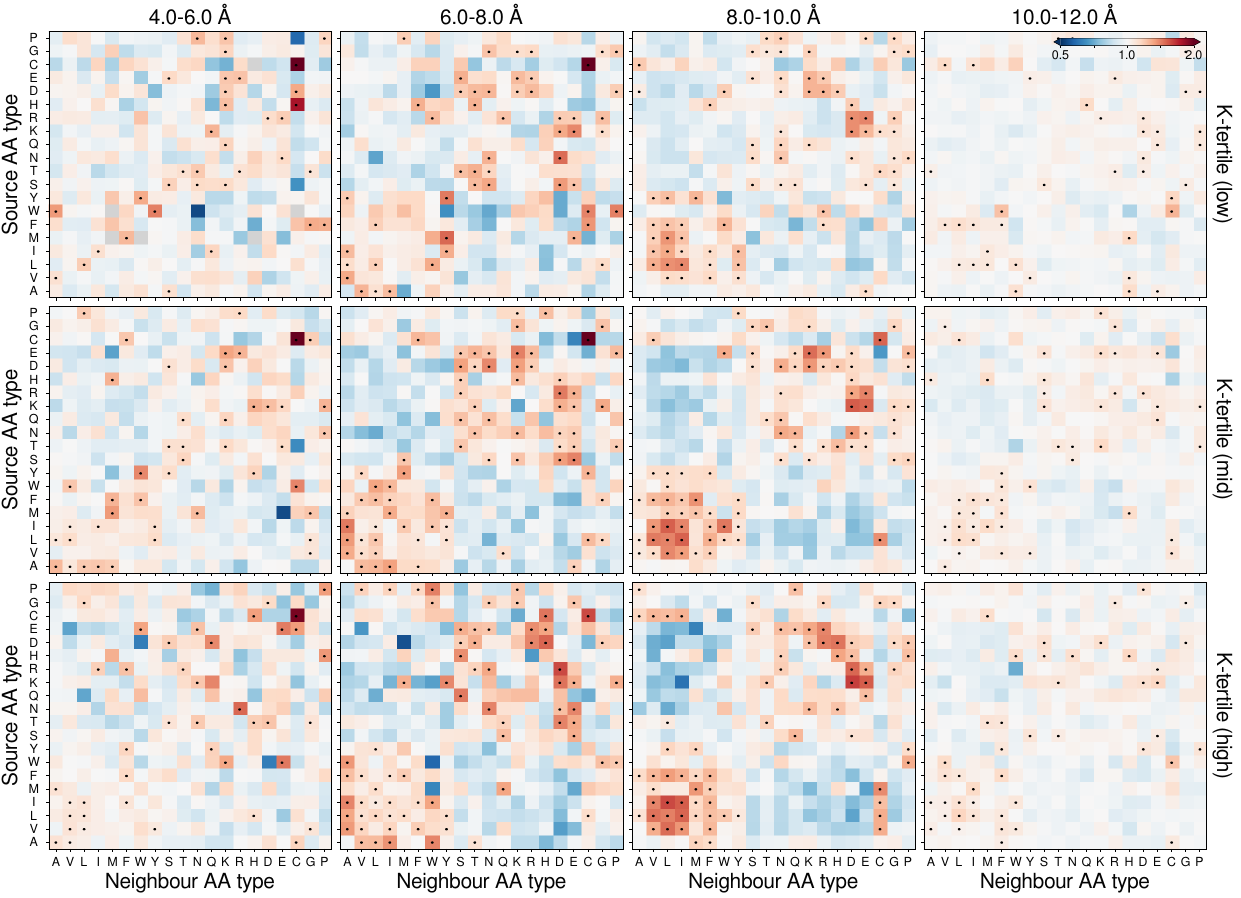}
    \caption[OA1 neighbor-count dependence of the amino-acid-pair maps]{
        \textbf{OA1 neighbor-count dependence of the amino-acid-pair maps.}
        Enrichment of the layer-1 budget-weighted score by residue type, for pairs with sequence distance $|i-j| \geq 6$, stratified by the number of neighbors $K$.
        Columns are uniformly binned C$\alpha$--C$\alpha$ distance ranges; rows show tertiles low ($0$--$30$) to high ($39$--$47$).
        Each cell is the geometric mean of the score over edges of a given (source, neighbour) type pair. Additive source and neighbour effects are removed within each panel.
        Colormaps are log-scaled and shared across panels.
        Dots: 95\% protein-level bootstrap confidence interval ($B=5000$) entirely above the additive background (heatmaps).
    }
    \label{fig:s3}
\end{figure}

\clearpage
\begin{table}[t]
\centering
\captionsetup{width=\textwidth}
\caption[Per-seed \textit{from-checkpoint} model metrics]{
    \textbf{Per-seed \textit{from-checkpoint} model metrics.}
    Sequence- and structure-based metrics for each architecture and training seed.
    \emph{Vanilla} is the released ProteinMPNN model; GAT3, OA3 and OA1 are initialized from this checkpoint and trained with three seeds each.
    The two lower blocks are sweeps of OA1, with all other settings as in the OA1 rows above: \emph{$r_{\max}$} varies the cutoff radius of the radial basis, and \emph{$\sigma$} varies the backbone-noise level of the checkpoint used for initialization.
    \emph{Mono.}: the 500 monomer chains of the evaluation set; \emph{Homo.} and \emph{Hetero.}: the 500 homomeric and 500 heteromeric complexes.
    \emph{Score}: negative log-likelihood of the native sequence given the backbone (lower is better).
    \emph{Rec.}: percentage of designed positions matching the native amino acid (higher is better).
    \emph{TM-score} and \emph{RMSD}: TM-score and C$\alpha$ RMSD between the native structure and the structure predicted by Boltz-2 from the designed sequence (higher and lower is better).
    \emph{TM-score $> 0.5$}: percentage of designs whose predicted structure exceeds a TM-score of 0.5, over all backbones (\emph{All}) and separately for backbones whose refolded native sequence reaches a TM-score of at most 0.5 (\emph{Native $\leq 0.5$}) or above 0.5 (\emph{Native $> 0.5$}).
    \emph{Native}: the native sequence refolded by Boltz-2; its values in the two native-TM subsets are 0 and 100\,\% by construction.
    Values are mean $\pm$ standard deviation over backbones.
    n/a: not applicable. n/c: not computed.
}
\label{tab:model-metrics-details}
\footnotesize
\begin{tabular}{ccccccccccc}
\toprule
Model & Seed & \multicolumn{7}{c}{Mono.} & Homo. & Hetero. \\
 \cmidrule(lr){3-11}
 & & Score & Rec. (\%) & TM-score & \multicolumn{3}{c}{Frac. TM-score $> 0.5$} (\%) & RMSD (\AA) & Rec. (\%) & Rec. (\%) \\
\cmidrule(lr){6-8}
 & & & & & All & $< 0.5$ & $> 0.5$ & \\
\midrule
Native  & n/a & n/a             & n/a             & $0.70 \pm 0.28$ & 69 & 0    & 1.00 & $8.7 \pm 8.4$ & n/a & n/a \\
\midrule
Vanilla & n/a & $0.88 \pm 0.10$ & $48 \pm 7$ & $0.69 \pm 0.24$ & 73 & 55 & 82 & $9.2 \pm 8.0$ & $49 \pm 8$ & $47 \pm 9$ \\
\midrule
\multirow{3}{*}{GAT3}    & 0   & $0.88 \pm 0.09$ & $47 \pm 6$ & $0.71 \pm 0.23$ & 77 & 64 & 83 & $8.7 \pm 7.7$ & $47 \pm 8$ & $46 \pm 9$\\ 
        & 1   & $0.81 \pm 0.11$ & $47 \pm 7$ & $0.70 \pm 0.24$ & 75 & 60 & 83 & $8.8 \pm 7.7$ & $48 \pm 8$ & $47 \pm 9$\\
        & 2   & $0.89 \pm 0.12$ & $47 \pm 6$ & $0.69 \pm 0.24$ & 74 & 52 & 84 & $9.1 \pm 7.7$ & $47 \pm 7$ & $46 \pm 9$\\
\midrule
\multirow{3}{*}{OA3}     & 0   & $0.76 \pm 0.11$ & $52 \pm 7$ & $0.65 \pm 0.25$ & 66 & 47 & 76 & $10.1 \pm 7.9$ & $53 \pm 8$ & $51 \pm 10$\\
        & 1   & $0.74 \pm 0.10$ & $53 \pm 7$ & $0.64 \pm 0.25$ & 65 & 47 & 74 & $10.4 \pm 7.9$ & $53 \pm 9$ & $51 \pm 9$\\
        & 2   & $0.73 \pm 0.11$ & $53 \pm 7$ & $0.64 \pm 0.25$ & 65 & 43 & 75 & $10.2 \pm 7.9$ & $54 \pm 8$ & $51 \pm 9$\\
\midrule
\multirow{3}{*}{OA1}     & 0   & $0.95 \pm 0.10$ & $46 \pm 6$ & $0.64 \pm 0.25$ & 67 & 50 & 75 & $10.1 \pm 7.6$ & $46 \pm 7$ & $45 \pm 8$\\
        & 1   & $0.90 \pm 0.10$ & $47 \pm 6$ & $0.64 \pm 0.25$ & 66 & 45 & 76 & $10.2 \pm 8.1$ & $47 \pm 7$ & $45 \pm 8$\\
        & 2   & $0.88 \pm 0.09$ & $47 \pm 7$ & $0.63 \pm 0.25$ & 63 & 44 & 72 & $10.6 \pm 8.1$ & $47 \pm 8$ & $46 \pm 9$\\
\midrule
\multicolumn{7}{l}{\emph{Cutoff radius $r_{\max}$ (\AA)}} \\
\multirow{3}{*}{$8.0$}  & 0 & $0.97 \pm 0.10$ & $46 \pm 6$ & n/c & n/c & n/c & n/c & n/c & n/c & n/c\\
                        & 1 & $0.92 \pm 0.10$ & $46 \pm 7$ & n/c & n/c & n/c & n/c & n/c & n/c & n/c \\
                        & 2 & $0.92 \pm 0.10$ & $47 \pm 6$ & n/c & n/c & n/c & n/c & n/c & n/c & n/c \\
\multirow{3}{*}{$10.0$} & 0 & $0.91 \pm 0.10$ & $47 \pm 7$ & n/c & n/c & n/c & n/c & n/c & n/c & n/c \\
                        & 1 & $0.92 \pm 0.10$ & $47 \pm 6$ & n/c & n/c & n/c & n/c & n/c & n/c & n/c \\
                        & 2 & $0.89 \pm 0.10$ & $47 \pm 7$ & n/c & n/c & n/c & n/c & n/c & n/c & n/c \\
\multirow{3}{*}{$14.0$} & 0 & $0.96 \pm 0.10$ & $46 \pm 6$ & n/c & n/c & n/c & n/c & n/c & n/c & n/c \\
                        & 1 & $0.90 \pm 0.10$ & $47 \pm 7$ & n/c & n/c & n/c & n/c & n/c & n/c & n/c \\
                        & 2 & $0.90 \pm 0.09$ & $47 \pm 7$ & n/c & n/c & n/c & n/c & n/c & n/c & n/c \\
\multirow{3}{*}{$16.0$} & 0 & $0.89 \pm 0.10$ & $47 \pm 6$ & n/c & n/c & n/c & n/c & n/c & n/c & n/c \\
                        & 1 & $0.89 \pm 0.10$ & $47 \pm 7$ & n/c & n/c & n/c & n/c & n/c & n/c & n/c \\
                        & 2 & $0.90 \pm 0.09$ & $46 \pm 7$ & n/c & n/c & n/c & n/c & n/c & n/c & n/c \\
\midrule
\multicolumn{7}{l}{\emph{Checkpoint noise $\sigma$ (\AA)}} \\
\multirow{3}{*}{$0.02$} & 0 & $0.95 \pm 0.10$ & $46 \pm 6$ & n/c & n/c & n/c & n/c & n/c & n/c & n/c \\
                        & 1 & $0.89 \pm 0.10$ & $47 \pm 6$ & n/c & n/c & n/c & n/c & n/c & n/c & n/c \\
                        & 2 & $0.88 \pm 0.10$ & $47 \pm 6$ & n/c & n/c & n/c & n/c & n/c & n/c & n/c \\
\multirow{3}{*}{$0.10$} & 0 & $0.91 \pm 0.10$ & $47 \pm 6$ & n/c & n/c & n/c & n/c & n/c & n/c & n/c \\
                        & 1 & $0.90 \pm 0.10$ & $47 \pm 6$ & n/c & n/c & n/c & n/c & n/c & n/c & n/c \\
                        & 2 & $0.87 \pm 0.10$ & $47 \pm 7$ & n/c & n/c & n/c & n/c & n/c & n/c & n/c \\
\multirow{3}{*}{$0.30$} & 0 & $0.90 \pm 0.10$ & $47 \pm 7$ & n/c & n/c & n/c & n/c & n/c & n/c & n/c \\
                        & 1 & $0.92 \pm 0.10$ & $47 \pm 6$ & n/c & n/c & n/c & n/c & n/c & n/c & n/c \\
                        & 2 & $0.88 \pm 0.10$ & $47 \pm 7$ & n/c & n/c & n/c & n/c & n/c & n/c & n/c \\
\bottomrule
\end{tabular}
\end{table}

\begin{table}[t]
\centering
\captionsetup{width=\textwidth}
\caption[Per-seed \textit{from-scratch} model metrics]{
    \textbf{Per-seed \textit{from-scratch} model metrics.}
    Score and recovery of each architecture trained on subsets of the training set, for each training seed.
    \emph{Fraction}: percentage of the training set used.
    Values are mean $\pm$ standard deviation over the 500 monomer chains of the evaluation set.
    Metrics are defined as in Table~\ref{tab:model-metrics-details}.
}
\label{tab:fraction-per-seed}
\footnotesize
\begin{tabular}{cccccccccc}
\toprule
Fraction (\%) & Seed & \multicolumn{2}{c}{Vanilla} & \multicolumn{2}{c}{GAT3} & \multicolumn{2}{c}{OA3} & \multicolumn{2}{c}{OA1} \\
\cmidrule(lr){3-4}
\cmidrule(lr){5-6}
\cmidrule(lr){7-8}
\cmidrule(lr){9-10}
 & & Score & Rec. (\%) & Score & Rec. (\%) & Score & Rec. (\%) & Score & Rec. (\%) \\
\midrule
\multirow{3}{*}{10}
  & 0 & $1.10 \pm 0.07$ & $35 \pm 5$ & $1.15 \pm 0.08$ & $34 \pm 5$ & $1.12 \pm 0.07$ & $34 \pm 5$ & $0.98 \pm 0.08$ & $36 \pm 5$ \\
  & 1 & $1.08 \pm 0.07$ & $34 \pm 5$ & $1.22 \pm 0.09$ & $33 \pm 5$ & $1.08 \pm 0.09$ & $36 \pm 5$ & $1.12 \pm 0.09$ & $35 \pm 5$ \\
  & 2 & $1.20 \pm 0.08$ & $34 \pm 5$ & $1.22 \pm 0.08$ & $34 \pm 5$ & $1.12 \pm 0.09$ & $35 \pm 5$ & $1.20 \pm 0.09$ & $35 \pm 5$ \\
\midrule
\multirow{3}{*}{20}
  & 0 & $1.05 \pm 0.09$ & $38 \pm 6$ & $1.03 \pm 0.09$ & $37 \pm 5$ & $0.90 \pm 0.10$ & $44 \pm 6$ & $0.95 \pm 0.09$ & $41 \pm 6$ \\
  & 1 & $1.02 \pm 0.08$ & $38 \pm 5$ & $1.03 \pm 0.09$ & $38 \pm 6$ & $0.96 \pm 0.09$ & $40 \pm 6$ & $1.09 \pm 0.09$ & $39 \pm 6$ \\
  & 2 & $1.01 \pm 0.09$ & $38 \pm 5$ & $1.07 \pm 0.09$ & $37 \pm 5$ & $0.94 \pm 0.10$ & $40 \pm 6$ & $1.00 \pm 0.09$ & $40 \pm 6$ \\
\midrule
\multirow{3}{*}{40}
  & 0 & $0.95 \pm 0.10$ & $42 \pm 6$ & $0.96 \pm 0.09$ & $41 \pm 6$ & $0.90 \pm 0.10$ & $44 \pm 6$ & $0.93 \pm 0.10$ & $44 \pm 6$ \\
  & 1 & $0.93 \pm 0.09$ & $41 \pm 6$ & $0.93 \pm 0.10$ & $41 \pm 6$ & $0.91 \pm 0.10$ & $44 \pm 6$ & $0.94 \pm 0.10$ & $44 \pm 6$ \\
  & 2 & $0.94 \pm 0.11$ & $42 \pm 6$ & $0.92 \pm 0.11$ & $42 \pm 6$ & $0.89 \pm 0.11$ & $45 \pm 6$ & $0.96 \pm 0.10$ & $44 \pm 6$ \\
\midrule
\multirow{3}{*}{80}
  & 0 & $0.94 \pm 0.10$ & $44 \pm 6$ & $0.92 \pm 0.10$ & $44 \pm 6$ & $0.80 \pm 0.10$ & $50 \pm 7$ & $0.95 \pm 0.11$ & $45 \pm 6$ \\
  & 1 & $0.90 \pm 0.10$ & $44 \pm 6$ & $0.91 \pm 0.10$ & $44 \pm 6$ & $0.80 \pm 0.10$ & $49 \pm 7$ & $0.92 \pm 0.10$ & $45 \pm 6$ \\
  & 2 & $0.93 \pm 0.09$ & $44 \pm 6$ & $0.89 \pm 0.09$ & $44 \pm 6$ & $0.84 \pm 0.10$ & $49 \pm 7$ & $0.95 \pm 0.10$ & $45 \pm 6$ \\
\midrule
\multirow{3}{*}{100}
  & 0 & $0.88 \pm 0.09$ & $44 \pm 6$ & $0.89 \pm 0.10$ & $45 \pm 6$ & $0.81 \pm 0.11$ & $51 \pm 7$ & $0.92 \pm 0.10$ & $46 \pm 6$ \\
  & 1 & $0.90 \pm 0.10$ & $45 \pm 6$ & $0.89 \pm 0.09$ & $44 \pm 6$ & $0.84 \pm 0.10$ & $50 \pm 7$ & $0.91 \pm 0.09$ & $46 \pm 6$ \\
  & 2 & $0.92 \pm 0.09$ & $43 \pm 6$ & $0.87 \pm 0.09$ & $45 \pm 6$ & $0.86 \pm 0.10$ & $48 \pm 7$ & $0.90 \pm 0.10$ & $46 \pm 6$ \\
\bottomrule
\end{tabular}
\end{table}

\begin{table}[t]
\centering
\captionsetup{width=\textwidth}
\caption[Attention and sequence-distance ablations]{
    \textbf{Attention and sequence-distance ablations.}
    Score and recovery of the seed-0 models when one component is perturbed at generation time.
    No model is retrained.
    \emph{Uniform}: attention weights over non-self neighbors are replaced by a uniform distribution that keeps each residue's non-self budget.
    \emph{Permuted}: attention weights of each residue are randomly permuted among its non-self neighbors, which keeps both the non-self budget and the set of weight values.
    The self weight is unchanged in both cases.
    \emph{Isotropic}: the predicted degree gates for $\ell \geq 1$ are set to zero, which leaves only the direction-independent $\ell = 0$ term; it does not apply to architectures without degree gates.
    \emph{Seq.\ distance}: the sequence offset fed to the positional encoding of every edge is fixed to 6, which removes sequence-separation information from the edge features.
    \emph{Layer}: encoder layers in which the perturbation is applied (L1--L3, or \emph{All}); for OA1, \emph{All} is its single layer.
    \emph{None}: the unmodified model, the common reference for all four perturbations.
    Values are mean $\pm$ standard deviation over the 500 monomer chains of the evaluation set.
    Metrics are defined as in Table~\ref{tab:model-metrics-details}.
    n/a: not applicable.
}
\label{tab:ablations}
\footnotesize
\begin{tabular}{llcccccccc}
\toprule
Model & Layer & \multicolumn{2}{c}{Uniform} & \multicolumn{2}{c}{Permuted} & \multicolumn{2}{c}{Isotropic} & \multicolumn{2}{c}{Seq. distance} \\
\cmidrule(lr){3-4}
\cmidrule(lr){5-6}
\cmidrule(lr){7-8}
\cmidrule(lr){9-10}
 & & Score & Rec. (\%) & Score & Rec. (\%) & Score & Rec. (\%) & Score & Rec. (\%) \\
\midrule
\multirow{2}{*}{Vanilla}
  & None  & $0.88 \pm 0.10$ & $48 \pm 7$ \\
  & All   & n/a & n/a & n/a & n/a & n/a & n/a  & $1.09 \pm 0.09$ & $41 \pm 6$ \\
\midrule
\multirow{5}{*}{GAT3}
  & None & $0.88 \pm 0.09$ & $47 \pm 6$ \\
  & L1   & $0.88 \pm 0.10$ & $47 \pm 7$ & $0.88 \pm 0.10$ & $47 \pm 6$ & n/a & n/a & n/a & n/a \\
  & L2   & $0.90 \pm 0.10$ & $46 \pm 6$ & $0.95 \pm 0.09$ & $45 \pm 6$ & n/a & n/a & n/a & n/a  \\
  & L3   & $0.88 \pm 0.10$ & $47 \pm 6$ & $0.88 \pm 0.10$ & $47 \pm 6$ & n/a & n/a & n/a & n/a \\
  & All  & $0.90 \pm 0.09$ & $46 \pm 6$ & $0.95 \pm 0.09$ & $46 \pm 6$ & n/a & n/a & $1.01 \pm 0.10$ & $42 \pm 6$  \\
\midrule
\multirow{5}{*}{OA3}
  & None & $0.76 \pm 0.11$ & $52 \pm 7$ \\
  & L1   & $0.78 \pm 0.10$ & $50 \pm 7$ & $1.19 \pm 0.10$ & $43 \pm 6$ & $0.77 \pm 0.11$ & $51 \pm 7$ & n/a & n/a \\
  & L2   & $0.89 \pm 0.09$ & $43 \pm 6$ & $1.21 \pm 0.10$ & $40 \pm 6$ & $0.96 \pm 0.10$ & $41 \pm 6$ & n/a & n/a \\
  & L3   & $0.83 \pm 0.11$ & $49 \pm 7$ & $0.91 \pm 0.13$ & $49 \pm 7$ & $0.85 \pm 0.11$ & $48 \pm 7$ & n/a & n/a \\
  & All  & $0.98 \pm 0.08$ & $34 \pm 5$ & $1.72 \pm 0.12$ & $30 \pm 5$ & $1.16 \pm 0.09$ & $30 \pm 5$ & $1.13 \pm 0.10$ & $39 \pm 6$ \\
\midrule
\multirow{2}{*}{OA1}
  & None & $0.95 \pm 0.10$ & $46 \pm 6$ \\
  & All  & $1.32 \pm 0.10$ & $29 \pm 4$ & $1.87 \pm 0.11$ & $25 \pm 4$ & $1.33 \pm 0.08$ & $29 \pm 4$ & $1.54 \pm 0.10$ & $27 \pm 5$  \\
\bottomrule
\end{tabular}
\end{table}

\begin{table}[t]
\centering
\captionsetup{width=\textwidth}
\caption[Per-seed \textit{from-checkpoint} model non-self attention budget]{
    \textbf{Per-seed \textit{from-checkpoint} model non-self attention budget.}
    Non-self attention budget per encoder layer for each attention-based architecture and training seed.
    Models are those of Table~\ref{tab:model-metrics-details}; Vanilla aggregates neighbor messages without attention weights and is not reported.
    \emph{Non-self budget}: percentage of a residue's attention weight assigned to residues other than itself, $100\,(1 - \alpha_{\mathrm{self}})$.
    \emph{L1--L3}: encoder layers.
    Values are medians over all residues of the 500 monomer chains of the evaluation set.
    n/a: not applicable.
}
\label{tab:non-self-budget-details}
\footnotesize
\begin{tabular}{lcccc}
\toprule
Model & Seed & \multicolumn{3}{c}{Non-self budget} (\%) \\
\cmidrule(lr){3-5}
 & & L1 & L2 & L3 \\
\midrule
GAT3 & 0 & 98 & 97 & 41 \\
     & 1 & 98 & 87 & 33 \\
     & 2 & 98 & 98 & 43 \\
\midrule
OA3  & 0 & 98 & 12 & 17 \\
     & 1 & 97 & 11 & 15 \\
     & 2 & 97 & 11 & 15 \\
\midrule
OA1  & 0 & 96 & n/a & n/a \\
     & 1 & 96 & n/a & n/a \\
     & 2 & 96 & n/a & n/a \\
\bottomrule
\end{tabular}
\end{table}

\begin{table}[t]
\centering
\captionsetup{width=\textwidth}
\caption[OA1 versus OA3: structure-paired comparison]{
    \textbf{OA1 versus OA3: structure-paired comparison.}
    Paired comparison of the OA1 and OA3 three-seed ensembles over the backbones of the monomeric evaluation set.
    Each metric is first averaged over the three training seeds of an architecture, which gives one OA1 and one OA3 value per backbone.
    \emph{OA1 median} and \emph{OA3 median}: medians of these seed-averaged values over backbones.
    \emph{Median $\Delta$}: median of the per-backbone differences OA3 $-$ OA1.
    \emph{Wilcoxon $p$}: two-sided Wilcoxon signed-rank test on the paired values.
    \emph{Condition}: all backbones, or backbones split by the TM-score of the refolded native sequence.
    Recovery is in \% and its $\Delta$ in percentage points.
    The test compares two fixed ensembles on this evaluation set and does not account for variability across training seeds.
    Metrics are defined as in Table~\ref{tab:model-metrics-details}.
}
\label{tab:model-metrics-oatest}
\footnotesize
\begin{tabular}{llcccc}
\toprule
Condition & Metric & OA1 median & OA3 median & Median $\Delta$ & Wilcoxon $p$ \\
\midrule
\multirow{4}{*}{All}
  & Score    & 0.90 & 0.72 & $-0.17$ & $6.3 \times 10^{-85}$ \\
  & Recovery & 48   & 54   & $6$     & $8.4 \times 10^{-85}$ \\
  & TM-score & 0.65 & 0.65 & $0.01$  & 0.03 \\
  & RMSD     & 8.8  & 8.7  & $-0.1$  & 0.45 \\
\midrule
\multirow{4}{*}{Native TM $\leq 0.5$}
  & Score    & 0.91 & 0.73 & $-0.17$ & $7.7 \times 10^{-28}$ \\
  & Recovery & 46   & 52   & $6$     & $8.4 \times 10^{-28}$ \\
  & TM-score & 0.50 & 0.48 & $0.00$  & 0.64 \\
  & RMSD     & 14.0 & 14.6 & $-0.1$  & 0.87 \\
\midrule
\multirow{4}{*}{Native TM $> 0.5$}
  & Score    & 0.89 & 0.72 & $-0.17$ & $2.7 \times 10^{-58}$ \\
  & Recovery & 48   & 54   & $6$     & $3.4 \times 10^{-58}$ \\
  & TM-score & 0.73 & 0.76 & $0.01$  & 0.02 \\
  & RMSD     & 6.7  & 6.7  & $-0.1$  & 0.33 \\
\bottomrule
\end{tabular}
\end{table}

\begin{table}[t]
\centering
\captionsetup{width=\textwidth}
\caption[OA1 persistence of the score maps]{
    \textbf{OA1 persistence of the score maps.}
    Agreement between the layer-1 score maps of a compared model and those of the reference model, OA1 seed 0.
    \emph{Reference}: the two other seeds of the reference model, and a randomly initialized OA module inserted in the Vanilla checkpoint.
    \emph{Cutoff radius} and \emph{Checkpoint noise}: the seed-0 OA1 sweep models of Table~\ref{tab:model-metrics-details}.
    \emph{Training fraction}: seed-0 OA1 models trained on the given percentage of the training set; these runs are separate from the reference, so the 100\,\% model is a distinct model.
    \emph{Other architectures}: layer 1 of the IPA and PT models.
    \emph{Score map}: budget-weighted score binned over distance $d$, polar angle $\theta$ and azimuth $\phi$, shown as the three two-dimensional projections $d \times \theta$, $d \times \phi$ and $\theta \times \phi$.
    \emph{Double-centered score map}: the same maps with row and column effects removed.
    \emph{$r$}: Pearson correlation between the two maps over the cells reliably estimated in both.
    \emph{$J$}: sign-matched Jaccard overlap of the cells whose 95\,\% interval lies entirely above or entirely below baseline in either map.
    Brackets: basic 95\,\% bootstrap intervals over 2{,}000 protein-level resamples drawn independently for each model; $J$ is a point estimate.
}
\label{tab:persistence-score}
\footnotesize
\begin{tabular}{lcccccc}
\toprule
 & \multicolumn{2}{c}{$d \times \theta$} & \multicolumn{2}{c}{$d \times \phi$} & \multicolumn{2}{c}{$\theta \times \phi$} \\
\cmidrule(lr){2-3} \cmidrule(lr){4-5} \cmidrule(lr){6-7}
Condition & $r$ {\scriptsize[95\% CI]} & $J$ & $r$ {\scriptsize[95\% CI]} & $J$ & $r$ {\scriptsize[95\% CI]} & $J$ \\
\midrule
\multicolumn{7}{c}{\textbf{Score map}} \\
\midrule
\multicolumn{7}{l}{\emph{Reference}} \\
Seed 1    & 0.98 \rci{0.98}{0.98} & 0.94 & 0.99 \rci{0.99}{0.99} & 0.95 & 0.99 \rci{0.99}{0.99} & 0.97 \\
Seed 2    & 0.99 \rci{0.99}{0.99} & 0.96 & 0.99 \rci{0.99}{0.99} & 0.95 & 0.99 \rci{0.99}{0.99} & 0.97 \\
Untrained & $-$0.24 \rci{$-$0.25}{$-$0.23} & 0.54 & 0.12 \rci{0.12}{0.13} & 0.58 & 0.01 \rci{0.01}{0.01} & 0.72 \\
\midrule
\multicolumn{7}{l}{\emph{Cutoff radius $r_{\max}$ (\AA)}} \\
8  & 0.77 \rci{0.77}{0.78} & 0.74 & 0.77 \rci{0.77}{0.78} & 0.85 & 0.84 \rci{0.84}{0.84} & 0.76 \\
10 & 0.73 \rci{0.73}{0.73} & 0.75 & 0.75 \rci{0.75}{0.76} & 0.84 & 0.91 \rci{0.91}{0.92} & 0.86 \\
14 & 0.67 \rci{0.67}{0.67} & 0.76 & 0.76 \rci{0.76}{0.76} & 0.74 & 0.90 \rci{0.90}{0.90} & 0.86 \\
16 & 0.63 \rci{0.63}{0.63} & 0.76 & 0.73 \rci{0.73}{0.74} & 0.73 & 0.88 \rci{0.88}{0.88} & 0.83 \\
\midrule
\multicolumn{7}{l}{\emph{Checkpoint noise $\sigma$ (\AA)}} \\
0.02 & 0.97 \rci{0.97}{0.97} & 0.94 & 0.95 \rci{0.95}{0.95} & 0.93 & 0.94 \rci{0.94}{0.94} & 0.95 \\
0.10 & 0.97 \rci{0.97}{0.97} & 0.94 & 0.95 \rci{0.94}{0.95} & 0.93 & 0.96 \rci{0.96}{0.96} & 0.95 \\
0.30 & 0.98 \rci{0.98}{0.99} & 0.94 & 0.99 \rci{0.99}{0.99} & 0.93 & 0.99 \rci{0.99}{0.99} & 0.96 \\
\midrule
\multicolumn{7}{l}{\emph{Training fraction (\%)}} \\
10  & 0.62 \rci{0.62}{0.62} & 0.76 & 0.59 \rci{0.59}{0.60} & 0.79 & 0.75 \rci{0.75}{0.76} & 0.94 \\
20  & 0.86 \rci{0.86}{0.86} & 0.84 & 0.83 \rci{0.83}{0.83} & 0.85 & 0.89 \rci{0.89}{0.90} & 0.94 \\
40  & 0.93 \rci{0.93}{0.93} & 0.80 & 0.89 \rci{0.89}{0.89} & 0.84 & 0.92 \rci{0.92}{0.92} & 0.94 \\
80  & 0.94 \rci{0.94}{0.94} & 0.80 & 0.88 \rci{0.88}{0.89} & 0.83 & 0.92 \rci{0.92}{0.92} & 0.91 \\
100 & 0.93 \rci{0.93}{0.94} & 0.79 & 0.89 \rci{0.89}{0.89} & 0.83 & 0.95 \rci{0.95}{0.95} & 0.94 \\
\midrule
\multicolumn{7}{l}{\emph{Other architectures}} \\
IPA & 0.06 \rci{0.05}{0.07} & 0.60 & 0.07 \rci{0.06}{0.07} & 0.56 & $-$0.11 \rci{$-$0.12}{$-$0.11} & 0.75 \\
PT  & 0.68 \rci{0.67}{0.68} & 0.66 & 0.72 \rci{0.71}{0.72} & 0.79 & 0.88 \rci{0.88}{0.88} & 0.93 \\
\midrule
\multicolumn{7}{c}{\textbf{Double-centered score map}} \\
\midrule
\multicolumn{7}{l}{\emph{Reference}} \\
Seed 1    & 0.94 \rci{0.94}{0.95} & 0.80 & 0.95 \rci{0.95}{0.96} & 0.85 & 0.98 \rci{0.98}{0.99} & 0.89 \\
Seed 2    & 0.97 \rci{0.97}{0.98} & 0.86 & 0.94 \rci{0.94}{0.95} & 0.84 & 0.97 \rci{0.97}{0.98} & 0.86 \\
Untrained & 0.05 \rci{0.04}{0.06} & 0.41 & 0.03 \rci{0.03}{0.04} & 0.42 & 0.18 \rci{0.18}{0.19} & 0.47 \\
\midrule
\multicolumn{7}{l}{\emph{Cutoff radius $r_{\max}$ (\AA)}} \\
8  & 0.47 \rci{0.44}{0.49} & 0.61 & 0.19 \rci{0.17}{0.23} & 0.40 & 0.49 \rci{0.49}{0.50} & 0.57 \\
10 & 0.70 \rci{0.69}{0.72} & 0.67 & 0.07 \rci{0.05}{0.08} & 0.52 & 0.72 \rci{0.72}{0.74} & 0.71 \\
14 & 0.89 \rci{0.89}{0.90} & 0.76 & 0.70 \rci{0.70}{0.71} & 0.74 & 0.81 \rci{0.81}{0.82} & 0.71 \\
16 & 0.87 \rci{0.87}{0.88} & 0.74 & 0.77 \rci{0.76}{0.77} & 0.74 & 0.81 \rci{0.81}{0.82} & 0.71 \\
\midrule
\multicolumn{7}{l}{\emph{Checkpoint noise $\sigma$ (\AA)}} \\
0.02 & 0.84 \rci{0.83}{0.85} & 0.75 & 0.74 \rci{0.73}{0.75} & 0.75 & 0.89 \rci{0.89}{0.90} & 0.81 \\
0.10 & 0.87 \rci{0.87}{0.88} & 0.76 & 0.73 \rci{0.72}{0.74} & 0.73 & 0.90 \rci{0.90}{0.91} & 0.81 \\
0.30 & 0.96 \rci{0.96}{0.96} & 0.81 & 0.96 \rci{0.96}{0.97} & 0.84 & 0.98 \rci{0.98}{0.99} & 0.87 \\
\midrule
\multicolumn{7}{l}{\emph{Training fraction (\%)}} \\
10  & 0.40 \rci{0.39}{0.41} & 0.57 & 0.08 \rci{0.07}{0.10} & 0.45 & 0.46 \rci{0.46}{0.48} & 0.67 \\
20  & 0.57 \rci{0.57}{0.58} & 0.65 & 0.45 \rci{0.44}{0.46} & 0.60 & 0.71 \rci{0.71}{0.72} & 0.75 \\
40  & 0.70 \rci{0.70}{0.71} & 0.69 & 0.53 \rci{0.52}{0.54} & 0.62 & 0.84 \rci{0.84}{0.85} & 0.75 \\
80  & 0.76 \rci{0.76}{0.77} & 0.71 & 0.49 \rci{0.49}{0.50} & 0.63 & 0.83 \rci{0.83}{0.84} & 0.76 \\
100 & 0.78 \rci{0.78}{0.79} & 0.71 & 0.56 \rci{0.55}{0.57} & 0.64 & 0.88 \rci{0.88}{0.88} & 0.78 \\
\midrule
\multicolumn{7}{l}{\emph{Other architectures}} \\
IPA & 0.48 \rci{0.48}{0.49} & 0.54 & 0.05 \rci{0.05}{0.05} & 0.47 & 0.02 \rci{0.01}{0.03} & 0.45 \\
PT  & 0.52 \rci{0.52}{0.53} & 0.65 & 0.42 \rci{0.41}{0.43} & 0.52 & 0.68 \rci{0.67}{0.69} & 0.72 \\
\bottomrule
\end{tabular}
\end{table}

\begin{table}[t]
\centering
\captionsetup{width=\textwidth}
\caption[OA1 neighbor-count dependence of the score maps]{
    \textbf{OA1 neighbor-count dependence of the score maps.}
    Edges are split into tertiles of $n$, the number of non-self neighbors of the attending residue, and the maps of each pair of tertiles of the same OA1 model (layer 1) are compared, for each training seed. $r$: Pearson correlation between the two maps over the cells reliably estimated in both; brackets give a basic (pivotal) 95\,\% bootstrap interval from 5{,}000 protein-level resamples shared by the three tertiles [lower bounds are truncated at $\hat r$]. $J$: sign-matched Jaccard overlap of the cells whose 95\,\% interval lies entirely above or entirely below baseline in either map (point estimate). 
    Tertiles are taken over all non-self edges at 4--12\,\AA{} (low: $n \leq 29$; mid: $29 < n \leq 38$; high: $n > 38$; $1.5$--$1.6 \times 10^6$ edges each).
    \emph{Score map}: budget-weighted score over uniformly binned distance $d$ (32 bins), polar angle $\theta$ (24 bins) and azimuth $\phi$ (36 bins), shown as three two-dimensional projections.
    \emph{Double-centered score map}: the same maps with row and column effects removed.
}
\label{tab:nbr-tertile-geom}
\footnotesize
\begin{tabular}{lccccccc}
\toprule
 & & \multicolumn{2}{c}{$d \times \theta$} & \multicolumn{2}{c}{$d \times \phi$} & \multicolumn{2}{c}{$\theta \times \phi$} \\
\cmidrule(lr){3-4} \cmidrule(lr){5-6} \cmidrule(lr){7-8}
Tertiles & Seed & $r$ {\scriptsize[95\,\% CI]} & $J$ & $r$ {\scriptsize[95\,\% CI]} & $J$ & $r$ {\scriptsize[95\,\% CI]} & $J$ \\
\midrule
\multicolumn{8}{c}{\textbf{Score map}} \\
\midrule
\multirow{3}{*}{Low vs mid} & 0 & 0.99 \rci{0.99}{0.99} & 0.96 & 0.99 \rci{0.99}{1.00} & 0.93 & 0.99 \rci{0.99}{1.00} & 0.96 \\
 & 1 & 0.99 \rci{0.99}{0.99} & 0.97 & 0.99 \rci{0.99}{1.00} & 0.93 & 0.99 \rci{0.99}{1.00} & 0.96 \\
 & 2 & 0.99 \rci{0.99}{0.99} & 0.96 & 0.99 \rci{0.99}{1.00} & 0.94 & 0.99 \rci{0.99}{1.00} & 0.95 \\
\addlinespace[2pt]
\multirow{3}{*}{Low vs high} & 0 & 0.97 \rci{0.97}{0.98} & 0.94 & 0.99 \rci{0.99}{0.99} & 0.91 & 0.98 \rci{0.98}{0.99} & 0.95 \\
 & 1 & 0.97 \rci{0.97}{0.98} & 0.93 & 0.99 \rci{0.99}{0.99} & 0.92 & 0.98 \rci{0.98}{0.99} & 0.97 \\
 & 2 & 0.97 \rci{0.97}{0.98} & 0.94 & 0.99 \rci{0.99}{0.99} & 0.92 & 0.98 \rci{0.98}{0.98} & 0.96 \\
\addlinespace[2pt]
\multirow{3}{*}{Mid vs high} & 0 & 0.99 \rci{0.99}{1.00} & 0.96 & 1.00 \rci{1.00}{1.00} & 0.96 & 0.99 \rci{0.99}{1.00} & 0.97 \\
 & 1 & 0.99 \rci{0.99}{1.00} & 0.95 & 1.00 \rci{1.00}{1.00} & 0.97 & 0.99 \rci{0.99}{1.00} & 0.97 \\
 & 2 & 0.99 \rci{0.99}{1.00} & 0.97 & 1.00 \rci{1.00}{1.00} & 0.96 & 0.99 \rci{0.99}{1.00} & 0.97 \\
\midrule
\multicolumn{8}{c}{\textbf{Double-centered score map}} \\
\midrule
\multirow{3}{*}{Low vs mid} & 0 & 0.94 \rci{0.94}{0.96} & 0.75 & 0.98 \rci{0.98}{0.99} & 0.87 & 0.97 \rci{0.97}{0.99} & 0.82 \\
 & 1 & 0.95 \rci{0.95}{0.97} & 0.80 & 0.98 \rci{0.98}{0.99} & 0.85 & 0.97 \rci{0.97}{0.99} & 0.83 \\
 & 2 & 0.94 \rci{0.94}{0.96} & 0.75 & 0.98 \rci{0.98}{0.99} & 0.85 & 0.96 \rci{0.96}{0.99} & 0.83 \\
\addlinespace[2pt]
\multirow{3}{*}{Low vs high} & 0 & 0.89 \rci{0.89}{0.90} & 0.71 & 0.96 \rci{0.96}{0.97} & 0.83 & 0.94 \rci{0.94}{0.96} & 0.80 \\
 & 1 & 0.89 \rci{0.89}{0.91} & 0.74 & 0.96 \rci{0.96}{0.97} & 0.81 & 0.95 \rci{0.95}{0.97} & 0.82 \\
 & 2 & 0.88 \rci{0.88}{0.90} & 0.68 & 0.96 \rci{0.96}{0.97} & 0.82 & 0.94 \rci{0.94}{0.96} & 0.80 \\
\addlinespace[2pt]
\multirow{3}{*}{Mid vs high} & 0 & 0.96 \rci{0.96}{0.98} & 0.85 & 0.99 \rci{0.99}{1.00} & 0.90 & 0.98 \rci{0.98}{1.00} & 0.88 \\
 & 1 & 0.97 \rci{0.97}{0.99} & 0.85 & 0.99 \rci{0.99}{1.00} & 0.90 & 0.98 \rci{0.98}{1.00} & 0.89 \\
 & 2 & 0.96 \rci{0.96}{0.98} & 0.83 & 0.99 \rci{0.99}{1.00} & 0.90 & 0.97 \rci{0.97}{1.00} & 0.86 \\
\bottomrule
\end{tabular}
\end{table}

\begin{table}[t]
\centering
\captionsetup{width=\textwidth}
\caption[OA1 attention score anisotropy by sequence separation]{
    \textbf{OA1 attention score anisotropy by sequence separation.}
    Anisotropic fraction of the layer-1 attention score, grouped by sequence separation $|i-j|$.
    \emph{Anisotropic fraction}: share of the spherical-harmonic power of an edge that depends on direction, $\sum_{\ell \geq 1} P_\ell / \sum_{\ell \geq 0} P_\ell$ with $P_\ell = \sum_m c_{\ell m}^2$.
    \emph{Untrained OA}: a randomly initialized OA module inserted in the Vanilla checkpoint.
    Values are means over all layer-1 edges of the 500 monomer chains of the evaluation set.
    Brackets: 95\,\% percentile intervals over 5{,}000 protein-level bootstrap resamples; they reflect sampling of evaluation proteins, not variability across training seeds.
}
\label{tab:seqdist-anisotropy}
\footnotesize
\begin{tabular}{ccccc}
\toprule
 & \multicolumn{3}{c}{OA1} & \\
\cmidrule(lr){2-4}
$|i-j|$ & Seed 0 & Seed 1 & Seed 2 & Untrained OA \\
\midrule
1        & 1.00 \rci{1.00}{1.00} & 1.00 \rci{1.00}{1.00} & 1.00 \rci{1.00}{1.00} & 0.92 \rci{0.92}{0.92} \\
2        & 0.96 \rci{0.96}{0.96} & 0.99 \rci{0.99}{0.99} & 1.00 \rci{1.00}{1.00} & 0.87 \rci{0.87}{0.87} \\
3        & 0.93 \rci{0.93}{0.93} & 0.94 \rci{0.94}{0.95} & 0.96 \rci{0.96}{0.96} & 0.66 \rci{0.66}{0.67} \\
4        & 0.88 \rci{0.88}{0.88} & 0.86 \rci{0.86}{0.86} & 0.84 \rci{0.84}{0.85} & 0.75 \rci{0.75}{0.76} \\
5        & 0.70 \rci{0.70}{0.70} & 0.87 \rci{0.87}{0.87} & 0.82 \rci{0.81}{0.82} & 0.65 \rci{0.64}{0.65} \\
$\geq 6$ & 0.67 \rci{0.67}{0.67} & 0.72 \rci{0.71}{0.72} & 0.65 \rci{0.65}{0.65} & 0.63 \rci{0.63}{0.63} \\
\bottomrule
\end{tabular}
\end{table}

\begin{table}[t]
\centering
\captionsetup{width=\textwidth}
\caption[OA1 Spearman correlation between atom-pair distance and attention score]{
    \textbf{OA1 Spearman correlation between atom-pair distance and OA1 attention score.}
    Spearman correlation $\rho$, within C$\alpha$--C$\alpha$ distance bins, between the layer-1 budget-weighted score of an edge and the distance from backbone atom $i$ of the attending residue to backbone atom $j$ of the attended residue, for each OA1 training seed. C$\beta$ is the virtual C$\beta$. Edges are all non-self edges with sequence separation $|i-j| \geq 6$ in the monomeric evaluation set ($2.1$--$2.2 \times 10^5$, $4.3 \times 10^5$, $1.1 \times 10^6$ and $1.8 \times 10^6$ edges per bin). $\rho < 0$: within the bin, a shorter distance between the two atoms goes with a higher score. Brackets: 95\% percentile intervals over 5{,}000 protein-level bootstrap resamples; they reflect sampling of test proteins, not variation across training seeds.
}
\label{tab:dist-corr-a}
\footnotesize
\begin{tabular}{lllcccc}
\toprule
 & & & \multicolumn{4}{c}{C$\alpha$--C$\alpha$ distance bin} \\
\cmidrule(lr){4-7}
Atom $i$ & Atom $j$ & Seed & 4--6\,\AA & 6--8\,\AA & 8--10\,\AA & 10--12\,\AA \\
\midrule
\multirow{15}{*}{N} & \multirow{3}{*}{N} & 0 & 0.08 \rci{0.07}{0.09} & 0.28 \rci{0.27}{0.28} & 0.27 \rci{0.27}{0.28} & 0.30 \rci{0.30}{0.31} \\
 &  & 1 & 0.11 \rci{0.10}{0.11} & 0.32 \rci{0.32}{0.33} & 0.21 \rci{0.21}{0.21} & 0.28 \rci{0.27}{0.28} \\
 &  & 2 & 0.10 \rci{0.10}{0.11} & 0.30 \rci{0.30}{0.31} & 0.27 \rci{0.26}{0.27} & 0.31 \rci{0.31}{0.32} \\
\addlinespace[1pt]
 & \multirow{3}{*}{C$\alpha$} & 0 & 0.07 \rci{0.06}{0.08} & 0.21 \rci{0.20}{0.21} & 0.23 \rci{0.23}{0.23} & 0.35 \rci{0.35}{0.36} \\
 &  & 1 & 0.08 \rci{0.07}{0.09} & 0.27 \rci{0.27}{0.28} & 0.15 \rci{0.14}{0.15} & 0.32 \rci{0.32}{0.32} \\
 &  & 2 & 0.07 \rci{0.07}{0.08} & 0.24 \rci{0.23}{0.24} & 0.16 \rci{0.16}{0.17} & 0.34 \rci{0.34}{0.35} \\
\addlinespace[1pt]
 & \multirow{3}{*}{C} & 0 & 0.02 \rci{0.01}{0.03} & 0.24 \rci{0.23}{0.24} & 0.26 \rci{0.26}{0.27} & 0.26 \rci{0.26}{0.27} \\
 &  & 1 & 0.03 \rci{0.02}{0.04} & 0.28 \rci{0.27}{0.28} & 0.18 \rci{0.18}{0.19} & 0.27 \rci{0.26}{0.27} \\
 &  & 2 & 0.01 \rci{0.00}{0.02} & 0.26 \rci{0.25}{0.26} & 0.19 \rci{0.19}{0.20} & 0.29 \rci{0.29}{0.30} \\
\addlinespace[1pt]
 & \multirow{3}{*}{O} & 0 & $-$0.07 \rci{$-$0.07}{$-$0.06} & 0.19 \rci{0.18}{0.19} & 0.22 \rci{0.21}{0.23} & 0.20 \rci{0.19}{0.20} \\
 &  & 1 & $-$0.04 \rci{$-$0.05}{$-$0.03} & 0.22 \rci{0.21}{0.22} & 0.16 \rci{0.15}{0.16} & 0.21 \rci{0.20}{0.21} \\
 &  & 2 & $-$0.05 \rci{$-$0.06}{$-$0.05} & 0.20 \rci{0.19}{0.21} & 0.15 \rci{0.15}{0.16} & 0.22 \rci{0.22}{0.23} \\
\addlinespace[1pt]
 & \multirow{3}{*}{C$\beta$} & 0 & 0.04 \rci{0.03}{0.05} & $-$0.03 \rci{$-$0.04}{$-$0.03} & 0.05 \rci{0.05}{0.06} & 0.28 \rci{0.28}{0.28} \\
 &  & 1 & 0.06 \rci{0.05}{0.06} & 0.03 \rci{0.02}{0.03} & 0.00 \rci{0.00}{0.01} & 0.23 \rci{0.23}{0.24} \\
 &  & 2 & 0.04 \rci{0.03}{0.04} & 0.00 \rci{$-$0.01}{0.00} & $-$0.02 \rci{$-$0.02}{$-$0.02} & 0.22 \rci{0.22}{0.23} \\
\midrule
\multirow{15}{*}{C$\alpha$} & \multirow{3}{*}{N} & 0 & $-$0.09 \rci{$-$0.09}{$-$0.08} & 0.08 \rci{0.07}{0.08} & 0.09 \rci{0.08}{0.09} & 0.29 \rci{0.28}{0.29} \\
 &  & 1 & $-$0.03 \rci{$-$0.04}{$-$0.02} & 0.10 \rci{0.10}{0.11} & 0.05 \rci{0.05}{0.05} & 0.29 \rci{0.29}{0.29} \\
 &  & 2 & $-$0.04 \rci{$-$0.05}{$-$0.04} & 0.11 \rci{0.10}{0.11} & 0.11 \rci{0.10}{0.11} & 0.33 \rci{0.33}{0.33} \\
\addlinespace[1pt]
 & \multirow{3}{*}{C$\alpha$} & 0 & $-$0.23 \rci{$-$0.24}{$-$0.23} & $-$0.18 \rci{$-$0.18}{$-$0.17} & $-$0.04 \rci{$-$0.04}{$-$0.03} & 0.47 \rci{0.47}{0.47} \\
 &  & 1 & $-$0.20 \rci{$-$0.20}{$-$0.19} & $-$0.13 \rci{$-$0.13}{$-$0.12} & $-$0.11 \rci{$-$0.11}{$-$0.10} & 0.49 \rci{0.48}{0.49} \\
 &  & 2 & $-$0.20 \rci{$-$0.21}{$-$0.20} & $-$0.13 \rci{$-$0.14}{$-$0.13} & $-$0.11 \rci{$-$0.11}{$-$0.11} & 0.51 \rci{0.51}{0.51} \\
\addlinespace[1pt]
 & \multirow{3}{*}{C} & 0 & $-$0.18 \rci{$-$0.19}{$-$0.17} & $-$0.02 \rci{$-$0.03}{$-$0.02} & 0.08 \rci{0.07}{0.08} & 0.26 \rci{0.25}{0.26} \\
 &  & 1 & $-$0.15 \rci{$-$0.16}{$-$0.14} & $-$0.01 \rci{$-$0.01}{0.00} & 0.02 \rci{0.02}{0.03} & 0.30 \rci{0.29}{0.30} \\
 &  & 2 & $-$0.16 \rci{$-$0.17}{$-$0.15} & 0.00 \rci{$-$0.01}{0.00} & 0.02 \rci{0.02}{0.03} & 0.32 \rci{0.31}{0.32} \\
\addlinespace[1pt]
 & \multirow{3}{*}{O} & 0 & $-$0.20 \rci{$-$0.21}{$-$0.19} & $-$0.01 \rci{$-$0.02}{$-$0.01} & 0.08 \rci{0.07}{0.09} & 0.17 \rci{0.17}{0.18} \\
 &  & 1 & $-$0.15 \rci{$-$0.16}{$-$0.15} & 0.00 \rci{$-$0.01}{0.00} & 0.03 \rci{0.02}{0.04} & 0.21 \rci{0.20}{0.21} \\
 &  & 2 & $-$0.17 \rci{$-$0.17}{$-$0.16} & 0.00 \rci{$-$0.01}{0.00} & 0.02 \rci{0.01}{0.03} & 0.23 \rci{0.22}{0.23} \\
\addlinespace[1pt]
 & \multirow{3}{*}{C$\beta$} & 0 & $-$0.20 \rci{$-$0.21}{$-$0.19} & $-$0.39 \rci{$-$0.39}{$-$0.38} & $-$0.15 \rci{$-$0.15}{$-$0.15} & 0.27 \rci{0.26}{0.27} \\
 &  & 1 & $-$0.16 \rci{$-$0.17}{$-$0.15} & $-$0.35 \rci{$-$0.35}{$-$0.34} & $-$0.18 \rci{$-$0.18}{$-$0.17} & 0.25 \rci{0.24}{0.25} \\
 &  & 2 & $-$0.19 \rci{$-$0.20}{$-$0.18} & $-$0.35 \rci{$-$0.36}{$-$0.35} & $-$0.22 \rci{$-$0.23}{$-$0.22} & 0.23 \rci{0.22}{0.23} \\
\midrule
\multirow{15}{*}{C} & \multirow{3}{*}{N} & 0 & 0.12 \rci{0.11}{0.13} & 0.28 \rci{0.28}{0.29} & 0.37 \rci{0.37}{0.37} & 0.38 \rci{0.38}{0.38} \\
 &  & 1 & 0.13 \rci{0.12}{0.14} & 0.29 \rci{0.29}{0.30} & 0.33 \rci{0.33}{0.33} & 0.38 \rci{0.38}{0.38} \\
 &  & 2 & 0.09 \rci{0.08}{0.10} & 0.31 \rci{0.30}{0.32} & 0.38 \rci{0.38}{0.39} & 0.42 \rci{0.42}{0.42} \\
\addlinespace[1pt]
 & \multirow{3}{*}{C$\alpha$} & 0 & 0.14 \rci{0.13}{0.14} & 0.18 \rci{0.18}{0.19} & 0.36 \rci{0.35}{0.36} & 0.47 \rci{0.47}{0.47} \\
 &  & 1 & 0.11 \rci{0.10}{0.12} & 0.19 \rci{0.19}{0.20} & 0.30 \rci{0.30}{0.31} & 0.47 \rci{0.47}{0.47} \\
 &  & 2 & 0.07 \rci{0.07}{0.08} & 0.21 \rci{0.20}{0.21} & 0.32 \rci{0.32}{0.33} & 0.49 \rci{0.49}{0.49} \\
\addlinespace[1pt]
 & \multirow{3}{*}{C} & 0 & 0.06 \rci{0.05}{0.06} & 0.17 \rci{0.17}{0.18} & 0.34 \rci{0.34}{0.34} & 0.38 \rci{0.38}{0.38} \\
 &  & 1 & 0.03 \rci{0.02}{0.04} & 0.17 \rci{0.17}{0.18} & 0.30 \rci{0.29}{0.30} & 0.40 \rci{0.40}{0.40} \\
 &  & 2 & 0.01 \rci{0.00}{0.02} & 0.19 \rci{0.18}{0.19} & 0.31 \rci{0.30}{0.31} & 0.42 \rci{0.42}{0.43} \\
\addlinespace[1pt]
 & \multirow{3}{*}{O} & 0 & $-$0.05 \rci{$-$0.05}{$-$0.04} & 0.14 \rci{0.13}{0.14} & 0.27 \rci{0.26}{0.28} & 0.28 \rci{0.28}{0.28} \\
 &  & 1 & $-$0.03 \rci{$-$0.04}{$-$0.03} & 0.14 \rci{0.13}{0.14} & 0.23 \rci{0.22}{0.23} & 0.31 \rci{0.30}{0.31} \\
 &  & 2 & $-$0.05 \rci{$-$0.06}{$-$0.05} & 0.15 \rci{0.14}{0.15} & 0.22 \rci{0.22}{0.23} & 0.33 \rci{0.32}{0.33} \\
\addlinespace[1pt]
 & \multirow{3}{*}{C$\beta$} & 0 & 0.06 \rci{0.06}{0.07} & $-$0.07 \rci{$-$0.08}{$-$0.07} & 0.15 \rci{0.15}{0.15} & 0.35 \rci{0.35}{0.35} \\
 &  & 1 & 0.05 \rci{0.04}{0.06} & $-$0.06 \rci{$-$0.06}{$-$0.05} & 0.12 \rci{0.12}{0.13} & 0.33 \rci{0.33}{0.34} \\
 &  & 2 & 0.01 \rci{0.00}{0.02} & $-$0.05 \rci{$-$0.05}{$-$0.04} & 0.11 \rci{0.10}{0.11} & 0.32 \rci{0.32}{0.32} \\
 \midrule
\multirow{15}{*}{O} & \multirow{3}{*}{N} & 0 & 0.09 \rci{0.09}{0.10} & 0.25 \rci{0.24}{0.25} & 0.32 \rci{0.32}{0.33} & 0.33 \rci{0.33}{0.33} \\
 &  & 1 & 0.08 \rci{0.07}{0.08} & 0.25 \rci{0.24}{0.26} & 0.29 \rci{0.28}{0.29} & 0.33 \rci{0.33}{0.33} \\
 &  & 2 & 0.04 \rci{0.03}{0.05} & 0.27 \rci{0.27}{0.28} & 0.34 \rci{0.34}{0.34} & 0.36 \rci{0.35}{0.36} \\
\addlinespace[1pt]
 & \multirow{3}{*}{C$\alpha$} & 0 & 0.08 \rci{0.07}{0.09} & 0.16 \rci{0.15}{0.16} & 0.30 \rci{0.30}{0.30} & 0.37 \rci{0.37}{0.38} \\
 &  & 1 & 0.05 \rci{0.04}{0.06} & 0.16 \rci{0.15}{0.16} & 0.26 \rci{0.25}{0.26} & 0.37 \rci{0.37}{0.37} \\
 &  & 2 & 0.01 \rci{0.01}{0.02} & 0.18 \rci{0.18}{0.18} & 0.29 \rci{0.28}{0.29} & 0.39 \rci{0.39}{0.39} \\
\addlinespace[1pt]
 & \multirow{3}{*}{C} & 0 & 0.06 \rci{0.05}{0.07} & 0.16 \rci{0.15}{0.16} & 0.32 \rci{0.31}{0.32} & 0.34 \rci{0.34}{0.35} \\
 &  & 1 & 0.03 \rci{0.02}{0.03} & 0.16 \rci{0.15}{0.16} & 0.28 \rci{0.27}{0.28} & 0.36 \rci{0.35}{0.36} \\
 &  & 2 & 0.00 \rci{$-$0.01}{0.00} & 0.18 \rci{0.17}{0.18} & 0.30 \rci{0.30}{0.30} & 0.37 \rci{0.37}{0.37} \\
\addlinespace[1pt]
 & \multirow{3}{*}{O} & 0 & $-$0.02 \rci{$-$0.03}{$-$0.01} & 0.14 \rci{0.14}{0.15} & 0.28 \rci{0.28}{0.29} & 0.30 \rci{0.30}{0.30} \\
 &  & 1 & $-$0.03 \rci{$-$0.04}{$-$0.02} & 0.14 \rci{0.13}{0.14} & 0.24 \rci{0.24}{0.24} & 0.32 \rci{0.31}{0.32} \\
 &  & 2 & $-$0.06 \rci{$-$0.07}{$-$0.05} & 0.15 \rci{0.15}{0.16} & 0.25 \rci{0.24}{0.25} & 0.33 \rci{0.33}{0.33} \\
\addlinespace[1pt]
 & \multirow{3}{*}{C$\beta$} & 0 & 0.05 \rci{0.04}{0.06} & $-$0.02 \rci{$-$0.03}{$-$0.02} & 0.17 \rci{0.17}{0.18} & 0.32 \rci{0.32}{0.32} \\
 &  & 1 & 0.02 \rci{0.01}{0.03} & $-$0.02 \rci{$-$0.02}{$-$0.01} & 0.15 \rci{0.14}{0.15} & 0.31 \rci{0.30}{0.31} \\
 &  & 2 & $-$0.02 \rci{$-$0.02}{$-$0.01} & 0.00 \rci{0.00}{0.00} & 0.15 \rci{0.14}{0.15} & 0.30 \rci{0.29}{0.30} \\
\midrule
\multirow{15}{*}{C$\beta$} & \multirow{3}{*}{N} & 0 & $-$0.59 \rci{$-$0.59}{$-$0.58} & $-$0.45 \rci{$-$0.45}{$-$0.44} & $-$0.54 \rci{$-$0.54}{$-$0.54} & $-$0.07 \rci{$-$0.07}{$-$0.06} \\
 &  & 1 & $-$0.56 \rci{$-$0.57}{$-$0.56} & $-$0.43 \rci{$-$0.44}{$-$0.43} & $-$0.56 \rci{$-$0.56}{$-$0.56} & $-$0.04 \rci{$-$0.04}{$-$0.03} \\
 &  & 2 & $-$0.55 \rci{$-$0.55}{$-$0.54} & $-$0.43 \rci{$-$0.44}{$-$0.43} & $-$0.50 \rci{$-$0.50}{$-$0.49} & $-$0.01 \rci{$-$0.01}{0.00} \\
\addlinespace[1pt]
 & \multirow{3}{*}{C$\alpha$} & 0 & $-$0.83 \rci{$-$0.84}{$-$0.83} & $-$0.80 \rci{$-$0.80}{$-$0.80} & $-$0.74 \rci{$-$0.75}{$-$0.74} & $-$0.11 \rci{$-$0.11}{$-$0.10} \\
 &  & 1 & $-$0.82 \rci{$-$0.82}{$-$0.81} & $-$0.79 \rci{$-$0.79}{$-$0.78} & $-$0.78 \rci{$-$0.78}{$-$0.78} & $-$0.07 \rci{$-$0.08}{$-$0.07} \\
 &  & 2 & $-$0.80 \rci{$-$0.80}{$-$0.79} & $-$0.80 \rci{$-$0.80}{$-$0.79} & $-$0.75 \rci{$-$0.75}{$-$0.75} & $-$0.05 \rci{$-$0.06}{$-$0.05} \\
\addlinespace[1pt]
 & \multirow{3}{*}{C} & 0 & $-$0.66 \rci{$-$0.66}{$-$0.65} & $-$0.56 \rci{$-$0.57}{$-$0.56} & $-$0.48 \rci{$-$0.48}{$-$0.47} & $-$0.08 \rci{$-$0.08}{$-$0.07} \\
 &  & 1 & $-$0.65 \rci{$-$0.65}{$-$0.64} & $-$0.56 \rci{$-$0.56}{$-$0.55} & $-$0.52 \rci{$-$0.52}{$-$0.51} & $-$0.02 \rci{$-$0.03}{$-$0.02} \\
 &  & 2 & $-$0.63 \rci{$-$0.64}{$-$0.63} & $-$0.56 \rci{$-$0.56}{$-$0.56} & $-$0.50 \rci{$-$0.50}{$-$0.49} & 0.00 \rci{$-$0.01}{0.00} \\
\addlinespace[1pt]
 & \multirow{3}{*}{O} & 0 & $-$0.52 \rci{$-$0.53}{$-$0.52} & $-$0.43 \rci{$-$0.44}{$-$0.43} & $-$0.33 \rci{$-$0.34}{$-$0.33} & $-$0.06 \rci{$-$0.06}{$-$0.06} \\
 &  & 1 & $-$0.49 \rci{$-$0.50}{$-$0.49} & $-$0.43 \rci{$-$0.43}{$-$0.43} & $-$0.37 \rci{$-$0.38}{$-$0.37} & $-$0.01 \rci{$-$0.01}{0.00} \\
 &  & 2 & $-$0.49 \rci{$-$0.50}{$-$0.48} & $-$0.43 \rci{$-$0.43}{$-$0.43} & $-$0.37 \rci{$-$0.37}{$-$0.36} & 0.01 \rci{0.00}{0.01} \\
\addlinespace[1pt]
 & \multirow{3}{*}{C$\beta$} & 0 & $-$0.68 \rci{$-$0.68}{$-$0.67} & $-$0.81 \rci{$-$0.81}{$-$0.81} & $-$0.66 \rci{$-$0.66}{$-$0.66} & $-$0.07 \rci{$-$0.07}{$-$0.06} \\
 &  & 1 & $-$0.65 \rci{$-$0.65}{$-$0.64} & $-$0.79 \rci{$-$0.80}{$-$0.79} & $-$0.68 \rci{$-$0.68}{$-$0.67} & $-$0.06 \rci{$-$0.07}{$-$0.06} \\
 &  & 2 & $-$0.65 \rci{$-$0.66}{$-$0.65} & $-$0.80 \rci{$-$0.80}{$-$0.80} & $-$0.69 \rci{$-$0.70}{$-$0.69} & $-$0.07 \rci{$-$0.08}{$-$0.07} \\
\bottomrule
\end{tabular}
\end{table}

\begin{table}[t]
\centering
\captionsetup{width=\textwidth}
\caption[OA1 persistence of the double-centered amino-acid-pair map]{
    \textbf{OA1 persistence of the double-centered amino-acid-pair map.}
    Same comparison as in Table~\ref{tab:persistence-score}, applied to the double-centered maps over (attending, attended) residue types.
    Pairs with sequence separation $|i-j| \geq 6$ are kept and split into four distance bins.
    Conditions, $r$, $J$ and brackets are as in Table~\ref{tab:persistence-score}.
    n/a: not applicable.
}
\label{tab:persistence-aa}
\footnotesize
\begin{tabular}{lcccccccc}
\toprule
 & \multicolumn{2}{c}{4--6\,\AA} & \multicolumn{2}{c}{6--8\,\AA} & \multicolumn{2}{c}{8--10\,\AA} & \multicolumn{2}{c}{10--12\,\AA} \\
\cmidrule(lr){2-3} \cmidrule(lr){4-5} \cmidrule(lr){6-7} \cmidrule(lr){8-9}
Condition & $r$ {\scriptsize[95\% CI]} & $J$ & $r$ {\scriptsize[95\% CI]} & $J$ & $r$ {\scriptsize[95\% CI]} & $J$ & $r$ {\scriptsize[95\% CI]} & $J$ \\
\midrule
\multicolumn{9}{l}{\emph{Reference}} \\
Seed 1    & 0.97 \rci{0.97}{1.00} & 0.75 & 0.98 \rci{0.98}{1.00} & 0.86 & 0.99 \rci{0.99}{1.00} & 0.89 & 0.97 \rci{0.97}{1.00} & 0.76 \\
Seed 2    & 0.97 \rci{0.97}{1.00} & 0.67 & 0.99 \rci{0.99}{1.00} & 0.90 & 0.99 \rci{0.99}{1.00} & 0.93 & 0.96 \rci{0.96}{1.00} & 0.69 \\
Untrained & $-$0.12 \rci{$-$0.23}{$-$0.07} & 0.04 & 0.04 \rci{$-$0.03}{0.12} & 0.06 & 0.24 \rci{0.21}{0.37} & 0.15 & $-$0.11 \rci{$-$0.23}{$-$0.06} & 0.03 \\
\midrule
\multicolumn{9}{l}{\emph{Cutoff radius $r_{\max}$ (\AA)}} \\
8  & 0.96 \rci{0.96}{1.00} & 0.66 & 0.90 \rci{0.90}{1.00} & 0.64 & n/a & n/a & n/a & n/a \\
10 & 0.97 \rci{0.97}{1.00} & 0.70 & 0.98 \rci{0.98}{1.00} & 0.86 & 0.92 \rci{0.92}{1.00} & 0.70 & n/a & n/a \\
14 & 0.96 \rci{0.96}{1.00} & 0.69 & 0.98 \rci{0.98}{1.00} & 0.88 & 0.99 \rci{0.99}{1.00} & 0.86 & 0.78 \rci{0.78}{0.99} & 0.48 \\
16 & 0.96 \rci{0.96}{1.00} & 0.66 & 0.98 \rci{0.98}{1.00} & 0.82 & 0.98 \rci{0.98}{1.00} & 0.84 & 0.78 \rci{0.78}{0.99} & 0.46 \\
\midrule
\multicolumn{9}{l}{\emph{Checkpoint noise $\sigma$ (\AA)}} \\
0.02 & 0.96 \rci{0.96}{1.00} & 0.69 & 0.98 \rci{0.98}{1.00} & 0.84 & 0.98 \rci{0.98}{1.00} & 0.85 & 0.92 \rci{0.92}{1.00} & 0.62 \\
0.10 & 0.97 \rci{0.97}{1.00} & 0.73 & 0.97 \rci{0.97}{1.00} & 0.85 & 0.98 \rci{0.98}{1.00} & 0.87 & 0.91 \rci{0.91}{1.00} & 0.60 \\
0.30 & 0.96 \rci{0.96}{1.00} & 0.70 & 0.98 \rci{0.98}{1.00} & 0.88 & 0.99 \rci{0.99}{1.00} & 0.89 & 0.96 \rci{0.96}{1.00} & 0.71 \\
\midrule
\multicolumn{9}{l}{\emph{Training fraction (\%)}} \\
10  & 0.87 \rci{0.87}{1.00} & 0.51 & 0.94 \rci{0.94}{1.00} & 0.74 & 0.87 \rci{0.87}{1.00} & 0.52 & 0.49 \rci{0.49}{0.71} & 0.20 \\
20  & 0.87 \rci{0.87}{1.00} & 0.53 & 0.96 \rci{0.96}{1.00} & 0.78 & 0.96 \rci{0.96}{1.00} & 0.77 & 0.80 \rci{0.80}{1.00} & 0.47 \\
40  & 0.94 \rci{0.94}{1.00} & 0.63 & 0.96 \rci{0.96}{1.00} & 0.80 & 0.97 \rci{0.97}{1.00} & 0.78 & 0.79 \rci{0.79}{1.00} & 0.45 \\
80  & 0.94 \rci{0.94}{1.00} & 0.63 & 0.98 \rci{0.98}{1.00} & 0.84 & 0.96 \rci{0.96}{1.00} & 0.78 & 0.75 \rci{0.75}{1.00} & 0.40 \\
100 & 0.92 \rci{0.92}{1.00} & 0.57 & 0.96 \rci{0.96}{1.00} & 0.79 & 0.97 \rci{0.97}{1.00} & 0.81 & 0.78 \rci{0.78}{1.00} & 0.44 \\
\midrule
\multicolumn{9}{l}{\emph{Other architectures}} \\
IPA & 0.06 \rci{0.00}{0.16} & 0.06 & 0.35 \rci{0.35}{0.49} & 0.23 & 0.17 \rci{0.14}{0.28} & 0.10 & 0.11 \rci{0.05}{0.22} & 0.12 \\
PT  & 0.89 \rci{0.89}{1.00} & 0.50 & 0.94 \rci{0.94}{1.00} & 0.76 & 0.98 \rci{0.98}{1.00} & 0.81 & 0.82 \rci{0.82}{1.00} & 0.51 \\
\bottomrule
\end{tabular}
\end{table}

\begin{table}[t]
\centering
\captionsetup{width=\textwidth}
\caption[OA1 neighbor-count dependence of the amino-acid-pair maps]{
    \textbf{OA1 neighbor-count dependence of the amino-acid-pair maps.}
    Same comparison as in Table~\ref{tab:nbr-tertile-geom}, applied to the double-centered maps over (attending, attended) residue types for pairs with $|i-j| \geq 6$, in four C$\alpha$--C$\alpha$ distance bins.
    Tertiles are taken over these edges (low: $n \leq 30$; mid: $30 < n \leq 39$; high: $n > 39$; $1.1$--$1.2 \times 10^6$ edges each).
}
\label{tab:nbr-tertile-aa}
\footnotesize
\begin{tabular}{lccccccccc}
\toprule
 & & \multicolumn{2}{c}{4--6\,\AA} & \multicolumn{2}{c}{6--8\,\AA} & \multicolumn{2}{c}{8--10\,\AA} & \multicolumn{2}{c}{10--12\,\AA} \\
\cmidrule(lr){3-4} \cmidrule(lr){5-6} \cmidrule(lr){7-8} \cmidrule(lr){9-10}
Tertiles & Seed & $r$ {\scriptsize[95\,\% CI]} & $J$ & $r$ {\scriptsize[95\,\% CI]} & $J$ & $r$ {\scriptsize[95\,\% CI]} & $J$ & $r$ {\scriptsize[95\,\% CI]} & $J$ \\
\midrule
\multirow{3}{*}{Low vs mid} & 0 & 0.28 \rci{0.26}{0.45} & 0.09 & 0.53 \rci{0.53}{0.74} & 0.26 & 0.63 \rci{0.63}{0.82} & 0.38 & 0.37 \rci{0.37}{0.56} & 0.16 \\
 & 1 & 0.29 \rci{0.28}{0.47} & 0.13 & 0.51 \rci{0.51}{0.73} & 0.24 & 0.59 \rci{0.59}{0.78} & 0.36 & 0.39 \rci{0.39}{0.60} & 0.15 \\
 & 2 & 0.29 \rci{0.28}{0.47} & 0.12 & 0.53 \rci{0.53}{0.74} & 0.23 & 0.66 \rci{0.66}{0.85} & 0.37 & 0.49 \rci{0.49}{0.69} & 0.26 \\
\addlinespace[2pt]
\multirow{3}{*}{Low vs high} & 0 & 0.18 \rci{0.14}{0.32} & 0.06 & 0.34 \rci{0.34}{0.52} & 0.15 & 0.55 \rci{0.55}{0.74} & 0.32 & 0.21 \rci{0.18}{0.36} & 0.11 \\
 & 1 & 0.16 \rci{0.11}{0.31} & 0.05 & 0.36 \rci{0.36}{0.54} & 0.18 & 0.54 \rci{0.54}{0.72} & 0.32 & 0.21 \rci{0.19}{0.36} & 0.11 \\
 & 2 & 0.19 \rci{0.15}{0.34} & 0.08 & 0.36 \rci{0.36}{0.54} & 0.16 & 0.57 \rci{0.57}{0.76} & 0.37 & 0.29 \rci{0.29}{0.46} & 0.19 \\
\addlinespace[2pt]
\multirow{3}{*}{Mid vs high} & 0 & 0.25 \rci{0.24}{0.41} & 0.10 & 0.48 \rci{0.48}{0.66} & 0.31 & 0.67 \rci{0.67}{0.82} & 0.44 & 0.29 \rci{0.27}{0.45} & 0.16 \\
 & 1 & 0.22 \rci{0.19}{0.37} & 0.08 & 0.48 \rci{0.48}{0.67} & 0.34 & 0.66 \rci{0.66}{0.83} & 0.44 & 0.29 \rci{0.28}{0.45} & 0.20 \\
 & 2 & 0.26 \rci{0.25}{0.43} & 0.10 & 0.50 \rci{0.50}{0.68} & 0.31 & 0.70 \rci{0.70}{0.86} & 0.47 & 0.37 \rci{0.37}{0.56} & 0.26 \\
\bottomrule
\end{tabular}
\end{table}

\begin{table}[t]
\centering
\captionsetup{width=\textwidth}
\caption[OA1 discrimination of the disulfide bond]{
    \textbf{OA1 discrimination of the disulfide bond.}
    Separation of two positive classes from a control class by the layer-1 budget-weighted score, at matched geometry.
    \emph{SSBOND}: Cys--Cys pairs annotated as SSBOND in the PDB header, intra- and inter-chain.
    \emph{Non-annotated Cys--Cys}: Cys--Cys pairs without an SSBOND record; a missing record is not evidence of absence, since reduced cysteines, metal-coordinating cysteines and alternate conformations fall in this class.
    \emph{Non-Cys pairs}: pairs in which neither residue is Cys, sampled from up to 500 random edges per entry so that their count in each stratum equals that of the non-annotated Cys--Cys pairs; the same sample serves as control in the second and third blocks.
    \emph{Matched on}: the quantities held fixed by stratification, among C$\alpha$--C$\alpha$ distance, virtual C$\beta$--C$\beta$ distance and $n$, the number of non-self neighbors of the attending residue (averaged over the two directions of a pair), which sets the per-neighbor baseline of the score.
    Strata are formed at quantiles of the rarer class within the range shared by both classes.
    \emph{Pairs}: positive and control pairs retained within the strata.
    \emph{AUROC}: area under the ROC curve, computed within each stratum and pooled with weights $n_{+}\,n_{-}$, which pools the Mann--Whitney statistics across strata.
    \emph{$\Delta$}: within-stratum difference in mean $\log_2$ score between the positive and the control class, pooled with weights $2/(1/n_{+} + 1/n_{-})$.
    \emph{$-d_{\mathrm{C}\beta}$}: the negative virtual C$\beta$--C$\beta$ distance used as the score, a geometric reference independent of the model and the seed; its $\Delta$ is in \AA.
    Structures are the full multi-chain PDB entries of the evaluation set; pairs with sequence separation $\geq 6$ are kept, and the two directed edges of a pair are averaged.
    Brackets: 95\,\% percentile intervals over 5{,}000 bootstrap resamples of PDB entries.
    n/a: not applicable.
}
\label{tab:ssbond-auroc}
\footnotesize
\begin{tabular}{lcccc}
\toprule
Matched on & Pairs & Seed & AUROC & $\Delta$ \\
\midrule
\multicolumn{5}{l}{\emph{SSBOND vs.\ non-annotated Cys--Cys}} \\
\multirow{3}{*}{C$\alpha$--C$\alpha$} & \multirow{3}{*}{3{,}566 / 1{,}426} & 0 & 0.92 \rci{0.89}{0.94} & 1.46 \rci{1.33}{1.60} \\
 &  & 1 & 0.91 \rci{0.88}{0.93} & 1.51 \rci{1.38}{1.65} \\
 &  & 2 & 0.92 \rci{0.89}{0.94} & 1.44 \rci{1.30}{1.57} \\
\addlinespace[2pt]
\multirow{3}{*}{C$\alpha$--C$\alpha$, $n$} & \multirow{3}{*}{3{,}501 / 1{,}363} & 0 & 0.91 \rci{0.88}{0.94} & 1.44 \rci{1.30}{1.58} \\
 &  & 1 & 0.91 \rci{0.87}{0.93} & 1.48 \rci{1.34}{1.63} \\
 &  & 2 & 0.91 \rci{0.88}{0.94} & 1.41 \rci{1.27}{1.55} \\
\addlinespace[2pt]
\multirow{3}{*}{C$\beta$--C$\beta$} & \multirow{3}{*}{2{,}515 / 487} & 0 & 0.55 \rci{0.48}{0.62} & 0.04 \rci{$-$0.05}{0.13} \\
 &  & 1 & 0.50 \rci{0.43}{0.58} & 0.01 \rci{$-$0.09}{0.11} \\
 &  & 2 & 0.54 \rci{0.47}{0.61} & 0.03 \rci{$-$0.07}{0.13} \\
\addlinespace[2pt]
\multirow{3}{*}{C$\beta$--C$\beta$, $n$} & \multirow{3}{*}{2{,}463 / 462} & 0 & 0.57 \rci{0.49}{0.64} & 0.09 \rci{0.01}{0.17} \\
 &  & 1 & 0.53 \rci{0.45}{0.60} & 0.06 \rci{$-$0.02}{0.16} \\
 &  & 2 & 0.56 \rci{0.48}{0.64} & 0.08 \rci{0.00}{0.17} \\
\addlinespace[2pt]
\multirow{3}{*}{C$\alpha$--C$\alpha$, C$\beta$--C$\beta$} & \multirow{3}{*}{2{,}360 / 416} & 0 & 0.56 \rci{0.49}{0.64} & 0.09 \rci{0.01}{0.18} \\
 &  & 1 & 0.52 \rci{0.43}{0.61} & 0.06 \rci{$-$0.02}{0.15} \\
 &  & 2 & 0.56 \rci{0.48}{0.63} & 0.08 \rci{0.00}{0.17} \\
\addlinespace[2pt]
\multirow{3}{*}{C$\alpha$--C$\alpha$, C$\beta$--C$\beta$, $n$} & \multirow{3}{*}{2{,}309 / 395} & 0 & 0.60 \rci{0.52}{0.67} & 0.15 \rci{0.07}{0.24} \\
 &  & 1 & 0.57 \rci{0.48}{0.65} & 0.12 \rci{0.03}{0.21} \\
 &  & 2 & 0.60 \rci{0.51}{0.68} & 0.13 \rci{0.05}{0.22} \\
\midrule
\multicolumn{5}{l}{\emph{SSBOND vs.\ non-Cys pairs}} \\
\multirow{3}{*}{C$\alpha$--C$\alpha$, $n$} & \multirow{3}{*}{3{,}501 / 1{,}363} & 0 & 0.93 \rci{0.91}{0.94} & 1.93 \rci{1.84}{2.02} \\
 &  & 1 & 0.93 \rci{0.91}{0.94} & 1.99 \rci{1.90}{2.08} \\
 &  & 2 & 0.93 \rci{0.91}{0.95} & 1.91 \rci{1.81}{2.00} \\
\addlinespace[2pt]
\multirow{3}{*}{C$\beta$--C$\beta$, $n$} & \multirow{3}{*}{2{,}463 / 462} & 0 & 0.63 \rci{0.58}{0.67} & 0.25 \rci{0.17}{0.32} \\
 &  & 1 & 0.64 \rci{0.60}{0.69} & 0.29 \rci{0.21}{0.37} \\
 &  & 2 & 0.64 \rci{0.59}{0.68} & 0.26 \rci{0.18}{0.33} \\
\addlinespace[2pt]
\multirow{3}{*}{C$\alpha$--C$\alpha$, C$\beta$--C$\beta$, $n$} & \multirow{3}{*}{2{,}309 / 395} & 0 & 0.66 \rci{0.61}{0.71} & 0.32 \rci{0.24}{0.39} \\
 &  & 1 & 0.66 \rci{0.61}{0.71} & 0.32 \rci{0.24}{0.40} \\
 &  & 2 & 0.66 \rci{0.61}{0.71} & 0.30 \rci{0.22}{0.37} \\
\midrule
\multicolumn{5}{l}{\emph{Non-annotated Cys--Cys vs.\ non-Cys pairs}} \\
\multirow{3}{*}{C$\alpha$--C$\alpha$, $n$} & \multirow{3}{*}{1{,}363 / 1{,}363} & 0 & 0.59 \rci{0.55}{0.63} & 0.57 \rci{0.41}{0.71} \\
 &  & 1 & 0.59 \rci{0.55}{0.63} & 0.58 \rci{0.41}{0.73} \\
 &  & 2 & 0.59 \rci{0.55}{0.63} & 0.57 \rci{0.41}{0.72} \\
\addlinespace[2pt]
\multirow{3}{*}{C$\beta$--C$\beta$, $n$} & \multirow{3}{*}{462 / 462} & 0 & 0.58 \rci{0.53}{0.64} & 0.16 \rci{0.06}{0.25} \\
 &  & 1 & 0.60 \rci{0.54}{0.66} & 0.22 \rci{0.11}{0.33} \\
 &  & 2 & 0.58 \rci{0.52}{0.64} & 0.18 \rci{0.07}{0.28} \\
\addlinespace[2pt]
\multirow{3}{*}{C$\alpha$--C$\alpha$, C$\beta$--C$\beta$, $n$} & \multirow{3}{*}{395 / 395} & 0 & 0.58 \rci{0.51}{0.63} & 0.14 \rci{0.05}{0.23} \\
 &  & 1 & 0.59 \rci{0.52}{0.65} & 0.17 \rci{0.07}{0.27} \\
 &  & 2 & 0.58 \rci{0.51}{0.64} & 0.14 \rci{0.05}{0.23} \\
\midrule
\multicolumn{5}{l}{\emph{Geometric reference: $-d_{\mathrm{C}\beta}$, SSBOND vs.\ non-annotated Cys--Cys}} \\
C$\alpha$--C$\alpha$ & 3{,}566 / 1{,}426 & n/a & 0.93 \rci{0.91}{0.95} & 1.68\,\AA{} \rci{1.53}{1.84} \\
\bottomrule
\end{tabular}
\end{table}

\begin{table}[t]
\centering
\captionsetup{width=\textwidth}
\caption[Attention parameter breakdown]{%
  \textbf{Attention parameter breakdown.}
  Learned parameters of the GAT and OA attention modules in one encoder layer, at the default edge feature dimension $d = 128$.
  \emph{Sub-module}: the parameterized component, with its layers and shapes.
  \emph{GAT}: a linear transform $\mathbf{W}$ with bias, followed by a score vector $\mathbf{a}$ without bias.
  \emph{OA}: the weight MLP $\mathrm{MLP}_\Psi$, which outputs one weight per pair of radial basis function and spherical-harmonic component, and the degree gate $\mathrm{MLP}_\sigma$, which outputs one scalar per angular degree.
  The radial basis and the spherical harmonics are fixed functions of the backbone geometry and carry no learned parameters.
  OA has 2.0 times as many parameters as GAT per layer.
}
\label{tab:attention-params}
\footnotesize
\begin{tabular}{llrr}
\toprule
\textbf{Sub-module} & \textbf{Layer} & \textbf{Shape} & \textbf{Parameters} \\
\midrule
\multicolumn{4}{c}{\textbf{GAT}} \\
\midrule
$\mathbf{W}$ (transform) & Linear $128 \to 128$ + bias & $128{\times}128 + 128$ & 16\,512 \\
$\mathbf{a}$ (score)     & Linear $128 \to 1$, no bias & $128{\times}1$         &    128  \\
\midrule
\multicolumn{3}{l}{\textbf{Total}} & \textbf{16\,640} \\
\midrule
\multicolumn{4}{c}{\textbf{OA}} \\
\midrule
\multirow{3}{*}{MLP$_\Psi$ (weight MLP)}
  & Linear $128 \to 128$ & $128{\times}128 + 128$ & 16\,512 \\
  & Linear $128 \to 64$  & $128{\times}64  + 64$  &  8\,256 \\
  & Linear $64  \to 72$  & $64{\times}72   + 72$  &  4\,680 \\
\cmidrule{3-4}
  & \textit{Subtotal}    &                        & \textbf{29\,448} \\
\midrule
\multirow{2}{*}{MLP$_\sigma$ (degree gate)}
  & Linear $128 \to 32$  & $128{\times}32  + 32$  &  4\,128 \\
  & Linear $32  \to 3$   & $32{\times}3    + 3$   &     99  \\
\cmidrule{3-4}
  & \textit{Subtotal}    &                        & \textbf{4\,227}  \\
\midrule
\multicolumn{3}{l}{\textbf{Total}}  & \textbf{33\,675} \\
\bottomrule
\end{tabular}
\end{table}

\begin{table}[t]
\centering
\captionsetup{width=\textwidth}
\caption[ProteinMPNN parameter breakdown]{%
  \textbf{ProteinMPNN parameter breakdown.}
  Parameter count of each model component, by architecture.
  All variants share the same features, projection heads and decoder layers; only the encoder attention module differs.
  \emph{Attn.\ overhead}: parameters added by the attention module over Vanilla, in absolute number and as a percentage of the Vanilla total.
  Per-layer attention counts are broken down in Table~\ref{tab:attention-params}.
}
\label{tab:full_model}
\footnotesize
\begin{tabular}{lrrr}
\toprule
\textbf{Component} & \textbf{Vanilla} & \textbf{GAT} & \textbf{OA} \\
\midrule
Features         &  54\,576 &  54\,576 &  54\,576 \\
\quad Positional embed. &   1\,072 &   1\,072 &   1\,072 \\
\quad Edge embedding    &  53\,248 &  53\,248 &  53\,248 \\
\quad Edge layer norm   &     256  &     256  &     256  \\
\midrule
Heads ($\mathbf{W}_e$, $\mathbf{W}_s$, $\mathbf{W}_\mathrm{out}$)
                        &  21\,909 &  21\,909 &  21\,909 \\
\midrule
Encoder ($\times 3$)   & 891\,264 & 941\,184 & 992\,289 \\
\quad per layer --- base  & 297\,088 & 297\,088 & 297\,088 \\
\quad per layer --- attn  &       0  &  16\,640 &  33\,675 \\
\midrule
Decoder ($\times 3$)   & 692\,736 & 692\,736 & 692\,736 \\
\midrule
\textbf{Total}         & \textbf{1\,660\,485} & \textbf{1\,710\,405} & \textbf{1\,761\,510} \\
\textbf{Attn. overhead}   & --- & +49\,920 & +101\,025 \\
\textbf{Attn. overhead (\%)} & --- & +3.0\% & +6.1\% \\
\bottomrule
\end{tabular}
\end{table}

\begin{table}[t]
\centering
\captionsetup{width=\textwidth}
\caption[ProteinMPNN runtime breakdown]{
    \textbf{ProteinMPNN runtime breakdown.}
    Wall-clock time of the encoder layers and of the attention module, and the runtime breakdown of the Vanilla model.
    \emph{MPNN-layer overhead}: forward (\emph{Fwd}) and backward (\emph{Bwd}) time of one encoder MPNN layer, with ratios relative to Vanilla.
    \emph{Attention-module overhead}: the same for the attention module alone, with ratios relative to GAT.
    The geometric inputs of OA are precomputed and excluded from these timings.
    \emph{Runtime breakdown}: time spent in the encoder layers, in the decoder layers including the output projection, and in the remainder (\emph{Other}), for one teacher-forced training step and one autoregressive generation call.
    Backward time is attributed to encoder or decoder from the order in which the layers finish their backward pass, so the training split is approximate.
    Forward and backward passes are timed separately.
    Each value is the mean over 50 iterations for the layer timings and 30 iterations for the breakdown, each after 10 warm-up iterations and averaged over three independent runs.
    For full training, the median wall-clock time per epoch over 100 epochs is 319\,s for Vanilla, 332\,s for GAT ($1.04\times$) and 356\,s for OA ($1.12\times$).
    All measurements use synthetic batches of 4 proteins of 256 residues in full precision on one NVIDIA RTX A5000 GPU.
}
\label{tab:runtime}
\footnotesize
\begin{tabular}{lcccc}
\toprule
\multicolumn{5}{l}{\emph{MPNN-layer overhead (relative to Vanilla)}} \\
Model & Fwd (ms) & Bwd (ms) & Fwd ratio & Bwd ratio \\
\midrule
Vanilla & 29.99 & 30.02 & 1.00 & 1.00 \\
GAT     & 33.77 & 36.01 & 1.13 & 1.20 \\
OA      & 41.00 & 44.54 & 1.37 & 1.48 \\
\midrule
\multicolumn{5}{l}{\emph{Attention-module overhead (relative to GAT)}} \\
Model & Fwd (ms) & Bwd (ms) & Fwd ratio & Bwd ratio \\
\midrule
GAT     & 3.20 & 3.92  & 1.00 & 1.00 \\
OA      & 9.95 & 12.31 & 3.11 & 3.15 \\
\midrule
\multicolumn{5}{l}{\emph{Runtime breakdown (Vanilla)}} \\
 & \multicolumn{2}{c}{Training} & \multicolumn{2}{c}{Generation} \\
\cmidrule(lr){2-3} \cmidrule(lr){4-5}
Phase & Time (ms) & Share (\%) & Time (ms) & Share (\%) \\
\midrule
Encoder & 27.36 & 50.5 & 11.29  & 1.8  \\
Decoder & 14.13 & 26.1 & 326.44 & 50.8 \\
Other   & 12.66 & 23.4 & 304.33 & 47.4 \\
\midrule
Total   & 54.15 & 100  & 642.06 & 100  \\
\bottomrule
\end{tabular}
\end{table}

\end{document}